\documentclass[11pt,a4paper]{article}
\usepackage[T1]{fontenc}
\usepackage{lmodern,microtype}
\usepackage{amsmath,amssymb,amsthm,mathtools}
\usepackage[margin=2.4cm]{geometry}
\usepackage{booktabs,array}
\usepackage{enumitem}
\usepackage{xcolor}
\usepackage[colorlinks=true,linkcolor=blue!50!black,citecolor=green!40!black,urlcolor=blue!60!black]{hyperref}
\setlist{itemsep=2pt,topsep=3pt}

\newcommand{\ZZ}{\mathbb{Z}}
\newcommand{\CC}{\mathbb{C}}
\newcommand{\RR}{\mathbb{R}}
\newcommand{\g}{\mathfrak{g}}
\newcommand{\Gw}{G^{\omega}}
\newcommand{\GO}{G^{\Omega}}
\newcommand{\GOH}{G^{\Omega_H}}
\newcommand{\GOQ}{G^{\Omega_Q}}
\newcommand{\Sym}{\operatorname{Sym}_{xy}}
\newcommand{\Symc}{\operatorname{Sym}_3}
\newcommand{\ch}[1]{\mathrm{#1}}
\newcommand{\F}{\mathcal F}
\newcommand{\cc}{\mathfrak c}

\theoremstyle{plain}
\newtheorem{mainthm}{Theorem}

\newtheorem*{thmBC}{Theorem B$'$}
\newtheorem{thm}{Theorem}[section]
\newtheorem{prop}[thm]{Proposition}
\newtheorem{cor}[thm]{Corollary}
\newtheorem{lem}[thm]{Lemma}
\theoremstyle{definition}
\newtheorem{defn}[thm]{Definition}
\newtheorem{example}[thm]{Example}
\theoremstyle{remark}
\newtheorem{rem}[thm]{Remark}
\numberwithin{equation}{section}

\title{Symmetry lifting and the Boussinesq hierarchy for\\ fourth-order two-component evolution systems}
\author{Shi Zhenhua}
\date{}
\hypersetup{pdftitle={Symmetry lifting and the Boussinesq hierarchy for fourth-order two-component evolution systems}}
\begin{document}
\maketitle

\begin{abstract}
We study homogeneous two-component evolution systems with positive weights and linear part $(u_4,-v_4)$. Suppose that one symmetry has linear part $(u_m,(-1)^{m+1}v_m)$ for some $m\ge2$, $m\ne4$. We prove that every $2$-approximate symmetry of order $k\ge2$ with the same spectral rule extends uniquely to a polynomial symmetry. For this spectrum, the quadratic part of the system determines the admissible orders $k\ge2$ by their residues modulo three. The lifting argument also applies at each finite degree of approximation. Its key step is to evaluate the cubic symmetry equations on two pairs of common linear factors. For a non-triangular quadratic part and weights $\mu,\nu\ge2$, we prove that a nontrivial symmetry exists if and only if both weights are two and independent rescalings of the fields give the fourth flow of the Boussinesq hierarchy. The classification holds over both the real and the complex numbers. An approximate symmetry through degree four at a single order $k\ge2$, $k\ne4$, already suffices. Through degree three there is exactly one additional system up to rescaling. It admits a $3$-approximate symmetry at every positive order coprime to three, but no nontrivial $4$-approximate symmetry.
\end{abstract}

\tableofcontents
%=====================================================================
\section{Introduction}\label{sec:introduction}

When does one generalised symmetry imply the existence of an infinite hierarchy? The symmetry approach to integrability \cite{MSS91,MSY87} makes this question central to the classification of evolution equations. In the formulation of van der Kamp and Sanders \cite[Conjecture~1]{vdKS02}, Fokas conjectured that a scalar equation with a time-independent generalised symmetry that is not a Lie point symmetry has infinitely many such symmetries, with $N$ symmetries required for an $N$-component system \cite{Fokas87}. For homogeneous polynomial scalar equations of positive weight, Sanders and Wang \cite{SW98} proved a one-symmetry result using symbolic representation and number theory \cite{Beu97}. See \cite{MNW08} for an account of the method.

For systems, the unrestricted implication fails. Beukers, Sanders and Wang proved that Bakirov's fourth-order two-component system has exactly one nontrivial symmetry \cite{BSW98} and studied the corresponding class of systems in \cite{BSW01}. Van der Kamp and Sanders \cite[\S4]{vdKS02} exhibited a two-component system with precisely two nontrivial symmetries. These examples are triangular. One equation evolves independently of the other component. Further examples in a different setting are discussed in \cite{MNW05}.

Van der Kamp \cite{vdK09} classified two-component systems admitting infinitely many approximate symmetries through degree two. A central question is which of these extend to genuine symmetries. Sanders and Wang \cite{SW04} treated second-order systems, and Mikhailov, Novikov and Wang \cite{MNW26} obtained global integrability criteria for odd-order systems. Related classifications include coupled KdV equations \cite{Fou03} and homogeneous nonevolutionary equations of Boussinesq type of spatial orders four and six \cite{MNW07}.

We consider systems with fourth-order linear part and opposite leading coefficients,
\[
 u_t=u_4+K^u_2+K^u_3+\cdots,\qquad
 v_t=-v_4+K^v_2+K^v_3+\cdots .
\]
Here $u_i=D^iu$, $v_i=D^iv$, and the subscript on $K_j$ denotes polynomial degree. We consider autonomous differential-polynomial symmetries without constant terms. We call a system integrable if it has symmetries of unbounded order. We measure order by the linear part, as specified in Section~\ref{sec:setting}.

\paragraph{Lifting.}
For positive weights, Theorem~\ref{thm:main} starts with a symmetry of order $m_0\ge2$, $m_0\ne4$, with linear part $(u_{m_0},(-1)^{m_0+1}v_{m_0})$. Every $2$-approximate symmetry of this spectral type and order $k\ge2$ then extends uniquely. Its admissible orders include all $k\ge4$ congruent to $1$ modulo $3$ (Corollary~\ref{cor:orders}). Corollary~\ref{cor:trunc} gives a finite version. If the starting symmetry satisfies the equations only through degree $p\ge3$, the extension is still valid through degree $p$.

\paragraph{Classification.}
For non-triangular quadratic parts and weights $\mu,\nu\ge2$, the spectrum of a nontrivial symmetry is forced by the quadratic equations. We prove that such a symmetry exists exactly when $\mu=\nu=2$ and independent rescalings of the fields give the Boussinesq fourth flow \eqref{eq:bq}. The rescalings can be chosen real for real systems. Theorems~\ref{thm:B} and B$'$ treat weights $(2,2)$. Theorem~\ref{thm:full} extends the classification to all $\mu,\nu\ge2$ and shows that the equations through degree four suffice.

\paragraph{Obstructions.}
Theorem~\ref{thm:C} identifies a class of systems with no nontrivial $3$-approximate symmetry. A subclass admits $2$-approximate symmetries at every positive order. System~\eqref{B:eq:cross} illustrates the next obstruction. It admits a $3$-approximate symmetry at every positive order coprime to three, but no nontrivial $4$-approximate symmetry. Proposition~\ref{prop:vdK} treats the non-triangular constant specialisations of entry 4.2 of \cite[\S10.4]{vdK09}, including inhomogeneous ones.

\paragraph{Proof strategy.}
The symbolic method turns extension into a divisibility problem. The Jacobi identity supplies part of the required divisibility. In two cubic channels the dispersion polynomials share linear factors at every order, so a coprimality argument alone leaves an obstruction. We evaluate it on those factors and show that its dependence on the order separates from its dependence on $K_2$. For the remaining factors we use the arithmetic of $(1+\sqrt{-7})/2$. At weights $(2,2)$, we restrict a cubic equation to a conic and deduce that the quadratic symmetry equations are solvable at order two. Four coefficients of its cubic bracket leave just two families. Their degree-four equations distinguish them.

\paragraph{Organisation.}
Section~\ref{sec:setting0} gives the setting and main statements. Sections~\ref{sec:symb}--\ref{sec:spec} establish the lifting and spectral results. Sections~\ref{sec:quad22}--\ref{sec:proofC} analyse the first two nonlinear degrees. Section~\ref{sec:proofB} proves the classification for weights $(2,2)$. Section~\ref{sec:remarks} gives the finite-degree classification, its extension to other weights and the application to entry 4.2.

%=====================================================================
\section{Setting and main results}\label{sec:setting0}

\subsection{Systems, weights and brackets}\label{sec:setting}
We consider two-component systems
\begin{equation}\label{eq:sys}
u_t=u_4+K^u_2+K^u_3+\cdots,\qquad v_t=-v_4+K^v_2+K^v_3+\cdots,
\end{equation}
where $u_i=D^iu$, $v_i=D^iv$, $D=\partial_x$, and $K^a_j$ ($a\in\{u,v\}$) is a differential polynomial that is homogeneous of degree $j$ in the dependent variables and their derivatives. We write $K=K_1+K_2+\cdots$ with $K_j=(K^u_j,K^v_j)$, so $K_1=(u_4,-v_4)$. The ratio of the leading coefficients is $\lambda=-1$.

Let $\g$ be the space of pairs $X=(X^u,X^v)$ of autonomous differential polynomials over $\CC$ without constant term, graded by degree, $\g=\bigoplus_{j\ge1}\g_j$. For $X\in\g$ (or a formal sum of homogeneous parts) we write $X_j$ for its degree-$j$ part. For $X,Y\in\g$ put
\[
[X,Y]=Y_*[X]-X_*[Y],
\]
where $Y_*[X]$ is the Fr\'echet derivative of $Y$ in the direction $X$. Each factor $u_i$ (resp.\ $v_i$) of $Y$ is replaced in turn by $D^iX^u$ (resp.\ $D^iX^v$) and the results are added. This is a Lie bracket. We have $[\g_i,\g_j]\subseteq\g_{i+j-1}$, so for the degree-$N$ part of a bracket
\begin{equation}\label{eq:deg}
[X,Y]_N=\sum_{i+j=N+1}[X_i,Y_j].
\end{equation}
A \emph{(generalised) symmetry} of \eqref{eq:sys} is $Q\in\g$ with $[K,Q]=0$.

\paragraph{Weights.} Fix real numbers $\mu,\nu>0$ and assign the weights $W(u_i)=\mu+i$, $W(v_i)=\nu+i$. We say $X\in\g$ is \emph{homogeneous of weight $\ell$} if $X^u$ is homogeneous of weight $\mu+\ell$ and $X^v$ of weight $\nu+\ell$. The system \eqref{eq:sys} is \emph{homogeneous} if $K$ is homogeneous of weight $4$. If $X,Y$ are homogeneous of weights $\ell,\ell'$, then $[X,Y]$ is homogeneous of weight $\ell+\ell'$. A monomial of degree $j$ has weight at least $j\min(\mu,\nu)$, so a homogeneous element of weight $\ell$ has no terms of degree $j>(\max(\mu,\nu)+\ell)/\min(\mu,\nu)$. In particular $K$ has finitely many nonzero $K_j$.

\begin{defn}
Let $p\ge1$. An element $Q^{(p)}=Q_1+\cdots+Q_p$ with $Q_j\in\g_j$ is a \emph{$p$-approximate symmetry} of \eqref{eq:sys} if $[K,Q^{(p)}]_d=0$ for $d=1,\dots,p$. (By \eqref{eq:deg}, $[K,Q^{(p)}]_d$ only involves $Q_1,\dots,Q_d$.) For a symmetry or a $p$-approximate symmetry, if $Q_1=(c\,u_k,\ d\,v_k)\neq0$ we say that the symmetry or approximate symmetry has \emph{order $k$} and \emph{spectrum} $(c,d)$. We say that the spectrum is of \emph{Boussinesq type} if
\begin{equation}\label{eq:spec}
d=(-1)^{k+1}c .
\end{equation}
\end{defn}
The name refers to the Boussinesq hierarchy (see \eqref{eq:bq}). The linear part $K_1$ itself has order $4$ and spectrum $(1,-1)$, and the $x$-translation $(u_1,v_1)$ has order $1$ and spectrum $(1,1)$, both of Boussinesq type. A symmetry or approximate symmetry of a single order is \emph{nontrivial} if its order is at least $2$ and different from $4$. We do not assign a single order to a sum of symmetries of different weights. A nonzero homogeneous symmetry has a diagonal linear part of a single order equal to its weight (Lemma~\ref{lem:inj}). For real systems one can take real and imaginary parts of the symmetry equations.

The term \emph{fourth order} refers to the linear part of $K$. For general positive weights, nonlinear terms can contain derivatives of higher order. For instance, weights $(3,1)$ allow the monomial $vv_5$ in $K_2^u$.

\subsection{Lifting approximate symmetries}\label{sec:mainA}
\begin{mainthm}\label{thm:main}
Let \eqref{eq:sys} be homogeneous for some weights $\mu,\nu>0$. Suppose that \eqref{eq:sys} has a symmetry $H$ with linear part
\[
H_1=\bigl(u_{m_0},\ (-1)^{m_0+1}v_{m_0}\bigr),\qquad m_0\ge2,\ m_0\ne4 .
\]
Let $k\ge2$ and let $Q_1+Q_2$ be a $2$-approximate symmetry of order $k$ with spectrum of Boussinesq type. Then there is a unique symmetry $Q$ of \eqref{eq:sys} of the form $Q=Q_1+Q_2+(\text{terms of degree}\ge3)$. It is a differential polynomial, homogeneous of weight $k$, and $[Q,H]=0$.
\end{mainthm}

No non-triangularity assumption is needed in Theorem \ref{thm:main}. The quadratic equation for $Q_2$ only depends on $K_2$, so Theorem \ref{thm:main} reduces the problem for this spectrum to the quadratic level. For $k\ge2$, $k\ne4$, whether that equation is solvable depends only on $k \bmod 3$ (Lemma \ref{lem:quadgcd}), and the divisibility conditions for the three residues are nested.

\begin{cor}\label{cor:orders}
Under the hypotheses of Theorem \ref{thm:main}, let $\mathcal O$ be the set of $k\ge2$ for which \eqref{eq:sys} has a symmetry of order $k$ with spectrum of Boussinesq type. Then $\mathcal O$ is the set of $k\ge2$ for which $K_2$ admits a $2$-approximate symmetry of order $k$ with spectrum of Boussinesq type, and there is a set of residues $\mathcal R\subseteq\ZZ/3\ZZ$ such that
\[
\mathcal O=\{k\ge2:\ k\bmod3\in\mathcal R\},\qquad
\mathcal R\in\bigl\{\{1\},\ \{1,2\},\ \{0,1,2\}\bigr\},\qquad m_0\bmod 3\in\mathcal R .
\]
Thus the alternatives for $\mathcal R$ are the three displayed sets if $m_0\equiv1$, $\{1,2\}$ or $\{0,1,2\}$ if $m_0\equiv2$, and $\{0,1,2\}$ if $m_0\equiv0\pmod3$. In particular $\mathcal O\supseteq\{k\ge4:\ k\equiv1\pmod3\}$ is infinite. All symmetries of \eqref{eq:sys} commute with one another.
\end{cor}

The residue of $m_0$ alone need not determine $\mathcal R$. Both a linear system and \eqref{eq:bq} admit $m_0=7$. The former has $\mathcal R=\{0,1,2\}$ and the latter has $\mathcal R=\{1,2\}$ (Example~\ref{ex:bq}).

We next give sufficient conditions for the spectrum to be of Boussinesq type.

\begin{prop}\label{prop:spec}
Assume that \eqref{eq:sys} is homogeneous with weights satisfying
\begin{equation}\label{eq:weights}
\mu,\nu\ge2,\qquad \mu<2\nu,\qquad \nu<2\mu ,
\end{equation}
and that the quadratic part is non-triangular, meaning that $K^u_2$ depends on $v$ and $K^v_2$ depends on $u$. Let $Q_1+Q_2$ be a $2$-approximate symmetry of order $k\ge2$ with spectrum $(c,d)\neq(0,0)$. Then $c\neq0$ and $d=(-1)^{k+1}c$. If moreover $K_2^u$ contains no terms of type $u_iv_j$ and $K^v_2$ contains none either, then $3\nmid k$.
\end{prop}

Both the coefficients of $K$ and the spectrum $(c,d)$ may be complex.

The next result combines Proposition~\ref{prop:spec}, Theorem~\ref{thm:main} and Corollary~\ref{cor:orders}. We treat the boundary of the weight range in Section~\ref{sec:remarks}.

\begin{cor}\label{cor:one}
Assume \eqref{eq:weights}, homogeneity and non-triangularity of $K_2$. If \eqref{eq:sys} has one nontrivial homogeneous symmetry, then every $2$-approximate symmetry of order $k\ge2$ extends uniquely to a symmetry, and \eqref{eq:sys} has symmetries of infinitely many orders.
\end{cor}

%---------------------------------------------------------------------
\subsection{\texorpdfstring{Weights $(2,2)$}{Weights (2,2)}}\label{sec:w22}
Let $\mu=\nu=2$, so $W(u_i)=W(v_i)=2+i$. A homogeneous system \eqref{eq:sys} then has $K^u$, $K^v$ of weight $6$, so it has the form
\begin{equation}\label{eq:sys22}
u_t=u_4+K^u_2+K^u_3,\qquad v_t=-v_4+K^v_2+K^v_3 ,
\end{equation}
where each component of $K_2$ has seven possible quadratic monomials of total derivative order two, giving fourteen coefficients in all. The cubic terms are spanned by $u^3,u^2v,uv^2,v^3$ in each component. There are no terms of degree $\ge4$. We use the quadratic forms
\[
\Gamma(a,b)=2a^2+3ab+2b^2,\quad L(a,b)=a^2+ab+b^2,\quad P(\xi,\zeta)=2\xi^2+\xi\zeta+\zeta^2,\quad P'(\xi,\zeta)=\xi^2+\xi\zeta+2\zeta^2 ,
\]
and the polynomials $\gamma_k(a,b)=(a+b)^k-a^k-b^k$. Note that $\gamma_4(a,b)=2ab\,\Gamma(a,b)$.

\paragraph{The family $\F$.} We write $\F$ for the set of quadratic parts
\begin{equation}\label{eq:F}
\begin{aligned}
K^u_2&=a_1\bigl(\tfrac43uu_2+u_1^2\bigr)+a_2\bigl(u_2v+\tfrac12u_1v_1+\tfrac12uv_2\bigr)+a_3\bigl(2vv_2+v_1^2\bigr)+e\,v_1^2,\\
K^v_2&=b_1\bigl(2uu_2+u_1^2\bigr)+f\,u_1^2+b_2\bigl(u_2v+u_1v_1+2uv_2\bigr)+b_3\bigl(\tfrac43vv_2+v_1^2\bigr),
\end{aligned}
\end{equation}
with parameters $(a_1,a_2,a_3,e;\ b_1,f,b_2,b_3)$. In the notation of \S\ref{sec:symb} their symbols are
\begin{equation}\label{eq:Fsym}
\begin{gathered}
k_{uu}=\tfrac{a_1}3\Gamma(\xi_1,\xi_2),\quad k_{uv}=\tfrac{a_2}2P(\xi,\zeta),\quad k_{vv}=a_3L(\zeta_1,\zeta_2)+e\,\zeta_1\zeta_2,\\
k'_{uu}=b_1L(\xi_1,\xi_2)+f\,\xi_1\xi_2,\quad k'_{uv}=b_2P'(\xi,\zeta),\quad k'_{vv}=\tfrac{b_3}3\Gamma(\zeta_1,\zeta_2).
\end{gathered}
\end{equation}
The quadratic part is \emph{non-triangular} if $K^u_2$ depends on $v$ and $K^v_2$ depends on $u$. For \eqref{eq:F} this means $(a_2,a_3,e)\ne0$ and $(b_1,f,b_2)\ne0$. By Lemma~\ref{lem:F}, if $K_1+K_2$ admits a $2$-approximate symmetry of Boussinesq type at some order $k\ge7$ with $k\equiv1\pmod3$, then $K_2\in\F$. The orders $1$ and $4$ impose no such condition, since translation and $K$ itself are always symmetries.

\paragraph{Rescaling.} For $\alpha,\beta\ne0$ the substitution $u=\alpha U$, $v=\beta V$ turns \eqref{eq:sys22} into a system of the same form, with $K_1$ unchanged and
\begin{equation}\label{eq:scal}
(a_1,a_2,a_3,e;\ b_1,f,b_2,b_3)\ \longmapsto\ \Bigl(\alpha a_1,\ \beta a_2,\ \tfrac{\beta^2}{\alpha}a_3,\ \tfrac{\beta^2}{\alpha}e;\ \ \tfrac{\alpha^2}{\beta}b_1,\ \tfrac{\alpha^2}{\beta}f,\ \alpha b_2,\ \beta b_3\Bigr),
\end{equation}
and $K^u_3(u,v)\mapsto\alpha^{-1}K^u_3(\alpha U,\beta V)$, $K^v_3(u,v)\mapsto\beta^{-1}K^v_3(\alpha U,\beta V)$. It maps symmetries to symmetries and preserves orders, spectra and homogeneity.

\paragraph{The Boussinesq fourth flow.} Let $S_0$ be the second-order system $u_\tau=u_2+(u-v)^2$, $v_\tau=-v_2+(u-v)^2$. With $\phi=u-v$, $\psi=u+v$ it becomes $\phi_\tau=\psi_2$, $\psi_\tau=\phi_2+2\phi^2$, i.e.\ the Boussinesq equation $\phi_{\tau\tau}=\phi_4+2(\phi^2)_2$. Its symmetry of order $4$ is
\begin{equation}\label{eq:bq}
\begin{aligned}
u_t&=u_4+4uu_2+3u_1^2-4u_2v-2u_1v_1-2uv_2+2vv_2+v_1^2+\tfrac43(u-v)^3,\\
v_t&=-v_4+2uu_2+u_1^2-2u_2v-2u_1v_1-4uv_2+4vv_2+3v_1^2+\tfrac43(u-v)^3 ,
\end{aligned}
\end{equation}
which we call the \emph{Boussinesq fourth flow}. It is homogeneous for $\mu=\nu=2$.
In the variables $(\phi,\psi)$ its right-hand side $F$ is
\[
 F^\phi=\psi_4+2D(\phi\psi_1),\qquad
 F^\psi=\phi_4+6\phi\phi_2+3\phi_1^2+\psi_1^2+\tfrac83\phi^3.
\]
To verify commutativity, let $\delta$ be the derivation commuting with $D$ and
given by $\delta\phi=\psi_2$, $\delta\psi=\phi_2+2\phi^2$. By the product rule,
\begin{align*}
 \delta F^\phi
 &=D\bigl[D^3(\phi_2+2\phi^2)+2\psi_2\psi_1+2\phi(\phi_3+4\phi\phi_1)\bigr]
 =D^2F^\psi,\\
 \delta F^\psi
 &=\psi_6+6\psi_2\phi_2+6\phi\psi_4+6\phi_1\psi_3
   +2\psi_1(\phi_3+4\phi\phi_1)+8\phi^2\psi_2\\
 &=(D^2+4\phi)F^\phi .
\end{align*}
These are exactly the two components of the linearisation of $S_0$ applied to $F$.
Thus $[S_0,K]=0$ for the system \eqref{eq:bq}.

For clarity, we give the normalisation relating these real equations to the
$A_2^{(1)}$ hierarchy \cite[\S2.1, Theorem~3.6 and \S6.1]{DS85}.
After complexification choose $s^2=-3$ and set
\[
 a=\phi,\qquad b=\tfrac12 a_1+\tfrac{1}{2s}\psi_1,\qquad
 \mathcal L=D^3+aD+b ,
\]
where subscripts on $a,b$ denote $x$-derivatives only in this paragraph. Let
$B_j=(\mathcal L^{j/3})_+$ denote the differential part, with the cube root
chosen to have leading term $D$. Writing this root as
$D+pD^{-1}+qD^{-2}+rD^{-3}+\cdots$ and cubing gives
$3p=a$, $3(q+p_1)=b$ and $3r+3q_1+p_2+3p^2=0$. Hence
\[
 B_2=D^2+\tfrac23a,\qquad
 B_4=D^4+\tfrac43aD^2+\tfrac23(a_1+2b)D
       +\tfrac29(a_2+3b_1+a^2).
\]
Using $Dg=gD+D(g)$ and the operator commutator $[B,\mathcal L]=B\mathcal L-\mathcal L B$ gives
\begin{align*}
 s[B_2,\mathcal L]&=\psi_2D+\tfrac12\psi_3+\tfrac{1}{2s}D(\phi_2+2\phi^2),\\
 3s[B_4,\mathcal L]&=F^\phi D+\tfrac12D(F^\phi)+\tfrac{1}{2s}D(F^\psi).
\end{align*}
Thus $\mathcal L_\tau=s[B_2,\mathcal L]$ and $\mathcal L_t=3s[B_4,\mathcal L]$.
The two systems are real potential forms of the second and fourth flows,
respectively, with the additive constants in $\psi_\tau$ and $\psi_t$ fixed by homogeneity.
In the coordinates \eqref{eq:F} the quadratic part of \eqref{eq:bq} is
\begin{equation}\label{eq:bqpar}
(a_1,a_2,a_3,e;\ b_1,f,b_2,b_3)=(3,-4,1,0;\ 1,0,-2,3).
\end{equation}

\paragraph{Classification.} Our second main result classifies the systems \eqref{eq:sys22} with non-triangular quadratic part admitting a nontrivial symmetry. Theorem \ref{thm:B} treats real coefficients, and Theorem B$'$ complex ones.
\begin{mainthm}\label{thm:B}
Consider a homogeneous system \eqref{eq:sys22} of weights $(2,2)$ with real coefficients and non-triangular quadratic part. The following are equivalent.
\begin{enumerate}[label=(\roman*)]
\item The system has a nontrivial homogeneous symmetry.
\item There are $\alpha,\beta\in\RR\setminus\{0\}$ such that the substitution $u=\alpha U$, $v=\beta V$ turns it into the Boussinesq fourth flow \eqref{eq:bq}.
\end{enumerate}
In that case, for every $k\ge2$ the homogeneous symmetries of weight $k$ form a space of dimension $1$ if $3\nmid k$ and $0$ if $3\mid k$, and all symmetries commute.
\end{mainthm}

\begin{thmBC}
Consider a homogeneous system \eqref{eq:sys22} of weights $(2,2)$ with complex coefficients and non-triangular quadratic part. Then it has a nontrivial homogeneous symmetry if and only if there are $\alpha,\beta\in\CC\setminus\{0\}$ such that $u=\alpha U$, $v=\beta V$ turns it into \eqref{eq:bq}.
\end{thmBC}

\begin{rem}\label{rem:hom}
(1) Assume the hypotheses on the system in Theorem~\ref{thm:B} or B$'$. Since $K$ is homogeneous, each weight component of a symmetry is itself a symmetry. Weights $0$ and $1$ give nothing new. A nonzero homogeneous symmetry of weight $\ell\in\{0,1\}$ has linear part $(c\,u_\ell,d\,v_\ell)$ (Lemma \ref{lem:inj}), and in the channels $\ch{u;uv}$, $\ch{u;vv}$, $\ch{v;uv}$, $\ch{v;uu}$ the polynomial $\GO_{\cc}$ has degree at most $\ell$, while $\Gw_{\cc}$ has degree $4$ and $\hat k_{\cc}$ degree at most $2$, so \eqref{eq:quad} forces $\hat k_{\cc}\GO_{\cc}=0$ there. For $\ell=0$ these four products are $-d\,k_{uv}$, $(c-2d)k_{vv}$, $-c\,k'_{uv}$, $(d-2c)k'_{uu}$, and non-triangularity gives $c=d=0$. Thus there is no nonzero symmetry of weight $0$. For $\ell=1$ the first two are $(c-d)\zeta\,k_{uv}$ and $(c-d)(\zeta_1+\zeta_2)k_{vv}$, so $c=d$, and the symmetry is a multiple of $(u_1,v_1)$ by Lemma \ref{lem:inj}(b). Thus a nonzero component of any weight outside $\{1,4\}$ gives a nontrivial homogeneous symmetry.

(2) Under the hypotheses of Theorem B or B$'$ a homogeneous symmetry of order $4$ is a multiple of $K$, by Proposition~\ref{prop:spec} and Lemma~\ref{lem:inj}. Thus the existence of a nontrivial homogeneous symmetry is equivalent to the existence of a symmetry outside the span of $(u_1,v_1)$ and $K$.

(3) In the integrable case, $K_2$ lies in family (I) of Lemma~\ref{B:lem:solve}, and the rescaling is explicit. In terms of \eqref{eq:F} one takes $\alpha=-2/b_2$, $\beta=-4/a_2$ (Remark \ref{B:rem:orbit}).
\end{rem}

\paragraph{A class without nontrivial symmetries.} Our third main result concerns systems in which the $v$-equation has no quadratic terms in $u$ alone.
\begin{defn}\label{def:C}
A system \eqref{eq:sys22} is in \emph{class $\mathcal C$} if $K_2\in\F$ with $b_1=f=0$ and $a_2b_2\ne0$. The parameters $a_1,a_3,e,b_3\in\CC$ and the cubic part $K_3$ are arbitrary. It is in \emph{class $\mathcal C_0$} if moreover $a_3=e=0$.
\end{defn}

Thus in class $\mathcal C$ the $v$-equation has no quadratic terms in $u$ alone, while $K^u_2$ may contain arbitrary multiples of $vv_2$ and $v_1^2$. In class $\mathcal C_0$ it contains neither. Since $a_2b_2\ne0$, the systems of class $\mathcal C$ are non-triangular.

\begin{mainthm}\label{thm:C}
Let \eqref{eq:sys22} be in class $\mathcal C$.
\begin{enumerate}[label=(\roman*)]
\item For every $m\ge2$, $m\ne4$, the system has no $3$-approximate symmetry of order $m$.
\item Every symmetry of \eqref{eq:sys22} in $\g$ is a linear combination of $(u_1,v_1)$ and $K$.
\item If \eqref{eq:sys22} is in class $\mathcal C_0$, then for every $m\ge1$ it has a $2$-approximate symmetry of order $m$. It is unique up to a constant factor and can be normalised to have linear part $(u_m,(-1)^{m+1}v_m)$.
\end{enumerate}
\end{mainthm}

So every system in $\mathcal C_0$ is approximately integrable at the quadratic level, to every order, yet it has only the two obvious symmetries. An example is
\begin{equation}\label{eq:ex}
\begin{aligned}
u_t&=u_4+4uu_2+3u_1^2-4u_2v-2u_1v_1-2uv_2+K^u_3,\\
v_t&=-v_4-2u_2v-2u_1v_1-4uv_2+4vv_2+3v_1^2+K^v_3,
\end{aligned}
\end{equation}
with $(a_1,a_2,b_2,b_3)=(3,-4,-2,3)$, $a_3=e=b_1=f=0$ and any cubic part. When $K_3$ is chosen as in \eqref{eq:bq}, this is the Boussinesq fourth flow \eqref{eq:bq} with its two pure quadratic expressions $2vv_2+v_1^2$ (in the $u$-equation) and $2uu_2+u_1^2$ (in the $v$-equation) removed. It is a system of the kind that Corollary \ref{cor:B} alone does not exclude (Example \ref{ex:w22}).

\begin{rem}\label{rem:mirror}
The map $(u,v,t)\mapsto(v,u,-t)$ preserves the form \eqref{eq:sys22}. It maps $\F$ to itself, exchanging the directions of $a_1,a_2,a_3,e$ with nonzero multiples of those of $b_3,b_2,b_1,f$, respectively. Hence the conclusions (i) and (ii) of Theorem \ref{thm:C} also hold for the mirror class defined by $K_2\in\F$ with $a_3=e=0$ and $a_2b_2\ne0$. Together, $\mathcal C$ and its mirror contain every $K_2\in\F$ with $e=f=0$, $a_2b_2\ne0$ and $a_3b_1=0$.
\end{rem}

\section{Symbolic representation}\label{sec:symb}

\subsection{Channels and symbols}
The degree-$j$ part of the component $X^a$ of $X\in\g$ splits according to how many of its $j$ factors are derivatives of $u$ and how many of $v$. We call a pair $\cc=(a;b_1\cdots b_j)$, with $a\in\{u,v\}$ and $b_1\cdots b_j$ a word in $u,v$ written with all $u$'s first, a \emph{channel} of degree $j$. For instance $\ch{u;uv}$ is the part of $X^u$ spanned by the monomials $u_pv_q$. To the channel-$\cc$ part of $X$ we associate its symbol $\hat x_{\cc}(\eta_1,\dots,\eta_j)$ \cite{MNW08}. A monomial $b_{1,i_1}\cdots b_{j,i_j}$ is sent to $\eta_1^{i_1}\cdots\eta_j^{i_j}$ averaged over the permutations of the variables of the same type. Symbols are the polynomials that are symmetric under permutations of same-type variables, and the correspondence is linear and bijective. We use $\xi$ for $u$-type and $\zeta$ for $v$-type variables in the quadratic channels, so that
\[
u_iu_j\leftrightarrow\tfrac12(\xi_1^i\xi_2^j+\xi_1^j\xi_2^i),\qquad u_iv_j\leftrightarrow\xi^i\zeta^j,\qquad v_iv_j\leftrightarrow\tfrac12(\zeta_1^i\zeta_2^j+\zeta_1^j\zeta_2^i).
\]
In the cubic channels we use $x,y,z$, the $u$-type variables first. For example $u_pu_qv_r\leftrightarrow\frac12(x^py^q+x^qy^p)z^r$ in channel $\ch{u;uuv}$, and the symbols in that channel are symmetric in $x,y$. We put $s=x+y+z$.

For the quadratic part we write
\[
k_{uu},\ k_{uv},\ k_{vv}\ \ (\text{channels }\ch{u;uu},\ch{u;uv},\ch{u;vv}),\qquad k'_{uu},\ k'_{uv},\ k'_{vv}\ \ (\text{channels }\ch{v;uu},\ch{v;uv},\ch{v;vv})
\]
for the symbols of $K_2$, and similarly $q_{uu},\dots,q'_{vv}$ for $Q_2$. In $k_{uv}(\xi,\zeta)$ and $k'_{uv}(\xi,\zeta)$ the first argument is the $u$-variable.

\subsection{Brackets with linear terms}
Put $\lambda_u=1$, $\lambda_v=-1$, so $K_1=(\lambda_uu_4,\lambda_vv_4)$. For a diagonal linear element $Q_1=(c_uu_k,c_vv_k)$ and a channel $\cc=(a;b_1\cdots b_j)$ define
\begin{equation}\label{eq:G}
\Gw_{\cc}(\eta)=\lambda_a\Bigl(\sum_{i=1}^j\eta_i\Bigr)^4-\sum_{i=1}^j\lambda_{b_i}\eta_i^4,\qquad
\GO_{\cc}(\eta)=c_a\Bigl(\sum_{i=1}^j\eta_i\Bigr)^k-\sum_{i=1}^jc_{b_i}\eta_i^k .
\end{equation}
We write $\GOQ_{\cc}$ and $\GOH_{\cc}$ to distinguish two linear parts. For a sum of diagonal terms of different orders we define $\GO_{\cc}$ by linearity.

\begin{lem}\label{lem:lin}
Let $P\in\g_j$, $j\ge1$, with symbol $\hat p_{\cc}$ in channel $\cc$. Then the symbol of $[K_1,P]$ in channel $\cc$ is $-\Gw_{\cc}\,\hat p_{\cc}$, and the symbol of $[P,Q_1]$ is $\GO_{\cc}\,\hat p_{\cc}$.
\end{lem}
\begin{proof}
$(K_1)_*[P]$ has $a$-component $\lambda_aD^4P^a$, with symbol $\lambda_a(\sum\eta_i)^4\hat p_{\cc}$. In $P_*[K_1]$ each factor $b_p$ ($b\in\{u,v\}$, $p\ge0$) is replaced in turn by $D^p(\lambda_bb_4)=\lambda_bb_{p+4}$. Before symmetrisation the replacement at position $i$ multiplies the corresponding monomial by $\lambda_{b_i}\eta_i^4$. Summing over the factors gives the multiplier $\sum_i\lambda_{b_i}\eta_i^4$, which is invariant under the averaging permutations. Hence $[K_1,P]=P_*[K_1]-(K_1)_*[P]$ has symbol $-\Gw_{\cc}\hat p_{\cc}$. The second statement is obtained by the same argument with $K_1$ replaced by $Q_1$ and the order of the bracket reversed.
\end{proof}

\begin{lem}\label{lem:inj}
For every channel of degree $j\ge2$, $\Gw_{\cc}\neq0$. Hence $\mathrm{ad}\,K_1=[K_1,\cdot\,]$ is injective on $\g_j$ for $j\ge2$. On $\g_1$ its kernel is spanned by the diagonal elements $(c\,u_k,d\,v_k)$, $k\ge0$. The following properties hold.
\begin{enumerate}[label=(\alph*)]
\item The linear part of a nonzero symmetry or $p$-approximate symmetry is nonzero and diagonal (a sum of terms $(c\,u_k,d\,v_k)$).
\item A symmetry is determined by its linear part, and so is a $p$-approximate symmetry.
\item Any two symmetries commute.
\end{enumerate}
\end{lem}
\begin{proof}
For $j\ge2$ the polynomial $\Gw_{\cc}$ contains the monomial $4\lambda_a\eta_1^3\eta_2$, which does not occur in $\sum\lambda_{b_i}\eta_i^4$. In degree one, $\Gw_{(a;b)}=(\lambda_a-\lambda_b)\eta^4$ vanishes if and only if $a=b$. (a) If $X\ne0$ is a symmetry or a $p$-approximate symmetry and $X_j$ its lowest nonzero part, then $0=[K,X]_j=[K_1,X_j]$ by \eqref{eq:deg}, so $j=1$ and $X_1$ is diagonal. (b) The difference of two symmetries (or two $p$-approximate symmetries) with the same linear part has lowest part in degree $\ge2$. Apply the argument of (a) (for $p$-approximate symmetries only in degrees $\le p$). (c) By the Jacobi identity $[Q,Q']$ is a symmetry. Its linear part $[Q_1,Q'_1]$ vanishes because diagonal linear operators commute. By (a) $[Q,Q']=0$.
\end{proof}

\subsection{The quadratic level}
By \eqref{eq:deg} and Lemma \ref{lem:lin}, $[K,Q]_2=[K_1,Q_2]+[K_2,Q_1]$, so, for diagonal $Q_1$, the pair $Q_1+Q_2$ is a $2$-approximate symmetry if and only if
\begin{equation}\label{eq:quad}
\hat q_{\cc}\,\Gw_{\cc}=\hat k_{\cc}\,\GO_{\cc}\qquad\text{for the six quadratic channels }\cc .
\end{equation}
Since $\Gw_{\cc}\neq0$, $Q_2$ is unique if it exists, and it exists if and only if $\Gw_{\cc}$ divides $\hat k_{\cc}\GO_{\cc}$ for every $\cc$. For $K_1=(u_4,-v_4)$ the six dispersion polynomials factor as follows.
\begin{equation}\label{eq:fac2}
\begin{aligned}
\Gw_{\ch{u;uu}}&=2\xi_1\xi_2(2\xi_1^2+3\xi_1\xi_2+2\xi_2^2), &
\Gw_{\ch{v;vv}}&=-2\zeta_1\zeta_2(2\zeta_1^2+3\zeta_1\zeta_2+2\zeta_2^2),\\
\Gw_{\ch{u;uv}}&=2\zeta(\xi+\zeta)(2\xi^2+\xi\zeta+\zeta^2), &
\Gw_{\ch{v;uv}}&=-2\xi(\xi+\zeta)(\xi^2+\xi\zeta+2\zeta^2),\\
\Gw_{\ch{u;vv}}&=2(\zeta_1^2+\zeta_1\zeta_2+\zeta_2^2)^2, &
\Gw_{\ch{v;uu}}&=-2(\xi_1^2+\xi_1\xi_2+\xi_2^2)^2 .
\end{aligned}
\end{equation}
Over $\CC$, with $w=\frac{1+\sqrt{-7}}2$ (so $w+\bar w=1$, $w\bar w=2$) and $\omega=e^{2\pi i/3}$,
\begin{equation}\label{eq:fac2C}
\begin{gathered}
2\xi^2+\xi\zeta+\zeta^2=(\zeta+w\xi)(\zeta+\bar w\xi),\qquad \xi^2+\xi\zeta+2\zeta^2=(\xi+w\zeta)(\xi+\bar w\zeta),\\
\zeta_1^2+\zeta_1\zeta_2+\zeta_2^2=(\zeta_1-\omega\zeta_2)(\zeta_1-\bar\omega\zeta_2).
\end{gathered}
\end{equation}

%=====================================================================
\section{An extension criterion}\label{sec:ext}

\begin{lem}\label{lem:step}
Let $H$ be a symmetry of \eqref{eq:sys} whose linear part $H_1=(c_uu_m,c_vv_m)$ is diagonal of a single order $m$, so that $\GOH_{\cc}$ is defined by \eqref{eq:G}. Let $N\ge2$, and let $Q'=Q_1+\cdots+Q_{N-1}$, $Q_j\in\g_j$, satisfy
\[
[K,Q']_d=0\quad\text{and}\quad[H,Q']_d=0\qquad(1\le d\le N-1).
\]
Put $E=[K,Q']_N$ and $W=[H,Q']_N$. The following statements hold.
\begin{enumerate}[label=(\roman*)]
\item In every channel $\cc$ of degree $N$,
\begin{equation}\label{eq:jac}
\Gw_{\cc}\,\hat w_{\cc}=\GOH_{\cc}\,\hat e_{\cc} .
\end{equation}
\item There is $Q_N\in\g_N$ with $[K,Q'+Q_N]_N=0$ if and only if $\Gw_{\cc}$ divides $\hat e_{\cc}$ for every channel $\cc$ of degree $N$. In that case $Q_N$ is unique, its symbols are $\hat q_{N,\cc}=\hat e_{\cc}/\Gw_{\cc}$, and also $[H,Q'+Q_N]_N=0$.
\end{enumerate}
\end{lem}
\begin{proof}
(i) Since $[K,H]=0$, the Jacobi identity gives $[K,[H,Q']]=[H,[K,Q']]$. Take degree-$N$ parts using \eqref{eq:deg}. Because $[H,Q']_j=0$ and $[K,Q']_j=0$ for $j\le N-1$, the only surviving terms give $[K_1,W]=[H_1,E]$. By Lemma \ref{lem:lin} the symbols are $-\Gw_{\cc}\hat w_{\cc}$ and $-\GOH_{\cc}\hat e_{\cc}$.

(ii) Adding $Q_N$ does not change the parts of degree $<N$, and $[K,Q'+Q_N]_N=E+[K_1,Q_N]$ has symbol $\hat e_{\cc}-\Gw_{\cc}\hat q_{N,\cc}$. This vanishes if and only if $\hat q_{N,\cc}=\hat e_{\cc}/\Gw_{\cc}$, which is a symbol (a polynomial with the right symmetry) if and only if $\Gw_{\cc}\mid\hat e_{\cc}$, because $\hat e_{\cc}$ and $\Gw_{\cc}$ have that symmetry. Uniqueness is Lemma \ref{lem:inj}. Finally $[H,Q'+Q_N]_N=W+[H_1,Q_N]$ has symbol $\hat w_{\cc}-\GOH_{\cc}\hat e_{\cc}/\Gw_{\cc}$, which is zero by \eqref{eq:jac}.
\end{proof}

Since $[K,Q_1]_1=[K_1,Q_1]=0$ and $[H,Q_1]_1=[H_1,Q_1]=0$ for diagonal $Q_1$, the lemma can be started at $N=2$ with $Q'=Q_1$. At $N=2$ the divisibility is exactly \eqref{eq:quad}, so for every $2$-approximate symmetry $Q_1+Q_2$ we obtain $[H,Q_1+Q_2]_2=0$ as well. The whole problem is therefore to show $\Gw_{\cc}\mid\hat e_{\cc}$ in degrees $N\ge3$. If $\Gw_{\cc}$ and $\GOH_{\cc}$ are coprime, this follows from \eqref{eq:jac}. For $H_1=(u_m,(-1)^{m+1}v_m)$ with $m\ge2$, $m\ne4$, coprimality holds for $N\ge4$ (Lemma \ref{lem:N4}) and for six of the eight cubic channels (Lemma \ref{lem:irr} and Proposition \ref{prop:L1}). For the remaining two cubic channels we use the explicit form of $\hat e_{\cc}$ (Proposition \ref{prop:L2}).

%=====================================================================
\section{An arithmetic lemma}\label{sec:arith}

Let $w=\frac{1+\sqrt{-7}}2$, a root of $X^2-X+2$, and define the Lucas sequences
\[
V_m=w^m+\bar w^m,\qquad U_m=\frac{w^m-\bar w^m}{\sqrt{-7}}\qquad(m\ge0).
\]
From $w+\bar w=1$, $w\bar w=2$ we get $V_{m+1}=V_m-2V_{m-1}$, $U_{m+1}=U_m-2U_{m-1}$ with $V_0=2$, $V_1=1$, $U_0=0$, $U_1=1$, so $V_m,U_m\in\ZZ$. Since $w^m=\frac12(V_m+U_m\sqrt{-7})$, taking norms gives
\begin{equation}\label{eq:norm}
V_m^2+7U_m^2=2^{m+2}.
\end{equation}

\begin{lem}\label{lem:arith}
For every integer $m\ge1$ the following assertions hold.
\begin{enumerate}[label=(\alph*)]
\item $V_m$ is odd and $U_m\neq0$. In particular $w^m\ne\bar w^m$.
\item $V_m=1$ if and only if $m\in\{1,4\}$.
\item $w^{2m}-w^m+2^m=0$ if and only if $m\in\{1,4\}$.
\end{enumerate}
\end{lem}
\begin{proof}
(a) $V_{m+1}\equiv V_m\pmod2$ and $V_1=1$, so $V_m$ is odd for $m\ge1$. If $U_m=0$ then $V_m^2=2^{m+2}$ by \eqref{eq:norm}, which is even.

(b) One computes $V_2=-3$, $V_3=-5$, $V_4=1$. Conversely, if $V_m=1$ then $7U_m^2=2^{m+2}-1$ by \eqref{eq:norm}. We show that $2^k-1=7y^2$ with $k\ge1$, $y\in\ZZ$, forces $k\in\{3,6\}$. Then $m+2\in\{3,6\}$.

\emph{$k=2j$ even.} Then $(2^j-1)(2^j+1)=7y^2$ with coprime odd factors, so one factor is a square and the other is $7$ times a square. Suppose first that $2^j-1=a^2$ and $2^j+1=7b^2$. For $j\ge2$, $2^j-1\equiv3\pmod 4$ is not a square, and $j=1$ gives $3=7b^2$. If $2^j+1=a^2$ and $2^j-1=7b^2$, then $2^j=(a-1)(a+1)$, so $a-1=2$, $a+1=4$, $j=3$, $k=6$.

\emph{$k$ odd.} As $2$ has order $3$ modulo $7$, write $k=3r$ with $r$ odd. Put $A=2^r$. Then
\[
 (A-1)(A^2+A+1)=7y^2.
\]
The factors are coprime because their gcd divides $3$ and $A\equiv2\pmod3$. One is a square and the other is seven times a square. Since $A^2<A^2+A+1<(A+1)^2$, the first factor must be a square. For $r\ge3$ this contradicts $A-1\equiv3\pmod4$. Thus $r=1$ and $k=3$.

(c) $w^m$ is a root of $X^2-V_mX+2^m$. If it is also a root of $X^2-X+2^m$, subtracting gives $(1-V_m)w^m=0$, so $V_m=1$. Conversely, if $V_m=1$ the two polynomials coincide.
\end{proof}

\begin{rem}
For the connection with Beukers' work \cite{Beu97}, put $\theta=w^2/2$. Then $1+\theta=w/2$, so part (c) controls the positive integer zeros of $(1+\theta)^m-\theta^m-1$ for this particular $\theta$.
\end{rem}

%=====================================================================
\section{The cubic level}\label{sec:cubic}

In this section $Q_1=(u_m,\chi_mv_m)$ with $\chi_m=(-1)^{m+1}$, $m\ge2$ (Boussinesq type, normalised by $c=1$), and $\GO$ refers to this $Q_1$.

\subsection{Factorisation and irreducibility}
The table lists the eight cubic channels with the variables of type $u$ first.
\begin{center}\small
\begin{tabular}{llll}
\toprule
channel & $\Gw_{\cc}$ & factor $F$ & $\GO_{\cc}$\\
\midrule
$\ch{u;uuu}$ & $C_1:=s^4-x^4-y^4-z^4$ & $C_1$ & $s^m-x^m-y^m-z^m$\\
$\ch{v;vvv}$ & $-C_1$ & $C_1$ & $\chi_m(s^m-x^m-y^m-z^m)$\\
$\ch{u;uuv}$ & $s^4-x^4-y^4+z^4=2(x+z)(y+z)\,\Theta$ & $\Theta$ & $s^m-x^m-y^m-\chi_mz^m$\\
$\ch{v;uvv}$ & $-s^4-x^4+y^4+z^4=-2(x+y)(x+z)\,\Theta'$ & $\Theta'$ & $\chi_ms^m-x^m-\chi_my^m-\chi_mz^m$\\
$\ch{u;uvv}$ & $C_3:=s^4-x^4+y^4+z^4$ & $C_3$ & $s^m-x^m-\chi_m(y^m+z^m)$\\
$\ch{v;uuv}$ & $-C_3'$, $C_3':=s^4+x^4+y^4-z^4$ & $C_3'$ & $\chi_ms^m-x^m-y^m-\chi_mz^m$\\
$\ch{u;vvv}$ & $C_4:=s^4+x^4+y^4+z^4$ & $C_4$ & $s^m-\chi_m(x^m+y^m+z^m)$\\
$\ch{v;uuu}$ & $-C_4$ & $C_4$ & $\chi_ms^m-x^m-y^m-z^m$\\
\bottomrule
\end{tabular}
\end{center}
where
\[
\Theta=2x^2+3xy+xz+2y^2+yz+z^2,\qquad \Theta'=x^2+xy+xz+2y^2+3yz+2z^2 .
\]
The two factorisations follow by expansion.

\begin{lem}\label{lem:irr}
$C_1$, $C_3$, $C_3'$, $C_4$, $\Theta$, $\Theta'$ are irreducible over $\CC$.
\end{lem}
\begin{proof}
We give a direct proof for the polynomials used here. The quadratic forms $\Theta$, $\Theta'$ have Gram determinant $3/2\ne0$, hence are irreducible. For $C_4$ we show that the plane quartic $C_4=0$ is smooth. A smooth plane curve is irreducible. At a singular point, $\partial_xC_4=4(s^3+x^3)=0$ and similarly for $y,z$, so $x^3=y^3=z^3=-s^3$. If $s=0$ then $x=y=z=0$. Otherwise scale to $s=1$, so $x=-\alpha$, $y=-\beta$, $z=-\gamma$ with $\alpha^3=\beta^3=\gamma^3=1$ and $\alpha+\beta+\gamma=-s=-1$. But a sum of three cube roots of unity equals $3\alpha$, $\alpha(2+\rho)$ with $\rho\in\{\omega,\bar\omega\}$, or $0$, and none of these is $-1$ ($|3\alpha|=3$, $|2+\rho|=\sqrt3$).

The same argument shows that $C_1=0$, $C_3=0$ and $C_3'=0$ are smooth plane quartics as well. A singular point leads to cube roots of unity $\alpha,\beta,\gamma$ with $\alpha+\beta+\gamma=1$ for $C_1$, and with $\alpha-\beta-\gamma=1$ for $C_3$ (similarly for $C_3'$), and neither is possible (for the second, $\beta+\gamma$ is $2\beta$ or minus the third cube root of unity, and $\alpha-2\beta\ne1$, $\alpha+\delta\ne1$ for cube roots of unity $\alpha,\beta,\delta$).
\end{proof}

\subsection{Coprimality away from the common factors}

\begin{prop}\label{prop:L1}
For every $m\ge2$, $m\ne4$, the factor $F$ in the table does not divide $\GO_{\cc}$. Consequently $\gcd(\Gw_{\cc},\GO_{\cc})=1$ for the six channels other than $\ch{u;uuv}$, $\ch{v;uvv}$, and $\gcd(\Theta,\GO_{\ch{u;uuv}})=\gcd(\Theta',\GO_{\ch{v;uvv}})=1$.
\end{prop}
\begin{proof}
The consequence follows from Lemma \ref{lem:irr}. We restrict the divisibility relation to a coordinate plane. If $F\mid G$ and $F|_{z=0}\neq0$, then $F|_{z=0}$ divides $G|_{z=0}$ (similarly for other coordinate planes). In cases (i)--(iv) we find a zero of the restricted $F$ at which the restricted $G$ has strictly smaller vanishing order. Case (v) requires a second-order expansion along the curve itself.

\emph{(i) $C_1$.} $C_1(x,y,0)=2xy(2x^2+3xy+2y^2)$ and $\GO(x,y,0)=(x+y)^m-x^m-y^m$. Take $(x,y)=(1,\theta)$ with $\theta=w^2/2=(w-2)/2$. Then $2\theta^2+3\theta+2=\frac12(w^2-w+2)=0$ and $1+\theta=w/2$, so
\[
(1+\theta)^m-\theta^m-1=-2^{-m}\bigl(w^{2m}-w^m+2^m\bigr)\neq0
\]
by Lemma \ref{lem:arith}(c). The channel $\ch{v;vvv}$ differs by the factor $\chi_m$.

\emph{(ii) $\Theta$, $\Theta'$.} $\Theta(x,y,0)=2x^2+3xy+2y^2$ with the same $\GO(x,y,0)$ as in (i). For $\ch{v;uvv}$ restrict to $x=0$, where $\Theta'(0,y,z)=2y^2+3yz+2z^2$ and $\GO(0,y,z)=\chi_m\bigl((y+z)^m-y^m-z^m\bigr)$. This is (i) again.

\emph{(iii) $C_3$, $C_3'$.} $C_3(x,y,0)=(x+y)^4-x^4+y^4=2y(x+y)(2x^2+xy+y^2)$ and $\GO(x,y,0)=(x+y)^m-x^m-\chi_my^m$. At $(1,t)$ with $t=-w$ (a root of $t^2+t+2$) we have $1+t=\bar w=2/w$ and
\[
(1+t)^m-1-\chi_mt^m=2^mw^{-m}-1+w^m=w^{-m}\bigl(w^{2m}-w^m+2^m\bigr)\neq0 .
\]
For $C_3'$ restrict to $y=0$, where $-C_3'(x,0,z)=-(x+z)^4-x^4+z^4=-2x(x+z)(x^2+xz+2z^2)$ and $\GO(x,0,z)=\chi_m(x+z)^m-x^m-\chi_mz^m$. At $(t,1)$, $t=-w$, this equals $\chi_mw^{-m}(w^{2m}-w^m+2^m)\neq0$.

\emph{(iv) $C_4$, $m\not\equiv1\pmod3$.} $C_4(x,y,0)=2(x^2+xy+y^2)^2$. At $(1,\omega,0)$, using $1+\omega=-\omega^2$ and $-\chi_m=(-1)^m$,
\[
\GO_{\ch{u;vvv}}(1,\omega,0)=(-\omega^2)^m-\chi_m(1+\omega^m)=(-1)^m(1+\omega^m+\omega^{2m}),
\]
which is $3(-1)^m\ne0$ if $3\mid m$. If $3\nmid m$ it vanishes, but $C_4|_{z=0}$ vanishes to second order along $y=\omega x$, so we also need $\partial_y\GO(1,\omega,0)=m(-1)^{m-1}\omega^{m-1}(\omega^{m-1}-1)$ to vanish. This fails for $m\equiv2\pmod3$. For $\ch{v;uuu}$ we have $\GO(1,\omega,0)=-(1+\omega^m+\omega^{2m})$ and $\partial_y\GO(1,\omega,0)=m\,\omega^{m-1}(\omega^{m-1}-1)$, with the same conclusion.

\emph{(v) $C_4$, $m\equiv1\pmod3$, $m\ge7$.} Here the slice $z=0$ is tangent to $C_4=0$ at $p=(1:\omega:0)$ and does not decide. Use affine coordinates $x=1$, $y=\omega+\eta$. Since $\partial_zC_4(p)=4(1+\omega)^3=-4\neq0$, near $p$ the curve is a graph $z=\varphi(\eta)$ with $\varphi$ analytic, $\varphi(0)=0$. From $C_4(1,\omega+\eta,0)=2\bigl((1+2\omega)\eta+\eta^2\bigr)^2=-6\eta^2+O(\eta^3)$ and $0=C_4(1,\omega+\eta,\varphi)=-6\eta^2-4\varphi+O(\eta^3,\eta\varphi,\varphi^2)$ we get $\varphi=-\tfrac32\eta^2+O(\eta^3)$. If $C_4\mid\GO$, then $\GO(1,\omega+\eta,\varphi(\eta))\equiv0$. On the other hand
\[
\GO(1,\omega+\eta,\varphi)=c_0+c_1\eta+\bigl(c_2-\tfrac32\partial_z\GO(p)\bigr)\eta^2+O(\eta^3),
\]
where $c_i$ are the Taylor coefficients of $\GO(1,\omega+\eta,0)$. We have $c_0=c_1=0$ by (iv). Since $\omega^{m-1}=1$, for $\ch{u;vvv}$, $c_2=\binom m2\bigl[(-\omega^2)^{m-2}-\chi_m\omega^{m-2}\bigr]=-(-1)^m\binom m2$ and $\partial_z\GO(p)=m(-\omega^2)^{m-1}=(-1)^{m-1}m$, so the $\eta^2$-coefficient is $(-1)^m\frac m2(4-m)\neq0$. For $\ch{v;uuu}$, $c_2=\binom m2$, $\partial_z\GO(p)=m$, and the coefficient is $\frac m2(m-4)\ne0$. This contradiction finishes the proof.
\end{proof}

\begin{rem}
For $m=4$ every $F$ divides $\GO_{\cc}$, since then $\GO_{\cc}=\Gw_{\cc}$. The proof detects this through Lemma \ref{lem:arith} and the factor $4-m$.
\end{rem}

\subsection{The obstruction on the common factors}
Let $Q_1+Q_2$ be a $2$-approximate symmetry (with $Q_1$ as above) and let $S$ denote the symbol of $[K_2,Q_2]$ in the channels $\ch{u;uuv}$ and $\ch{v;uvv}$. On the line $z=-x$ we have $s=y$ and
\[
\Gw_{\ch{u;uuv}}(x,y,-x)=0,\qquad \GO_{\ch{u;uuv}}(x,y,-x)=-x^m-\chi_m(-x)^m=0,
\]
because $\chi_m(-1)^m=-1$. Likewise $\Gw_{\ch{v;uvv}}$ and $\GO_{\ch{v;uvv}}$ vanish on $y=-x$.

\begin{prop}\label{prop:L2}
For every $m\ge2$,
\begin{align}
S_{\ch{u;uuv}}(x,y,-x)&=\tfrac m4\bigl(y^{m-4}-x^{m-4}\bigr)\,B(x,y),\label{eq:R}\\
S_{\ch{v;uvv}}(x,-x,z)&=\tfrac m4\bigl((-z)^{m-4}-x^{m-4}\bigr)\,B'(x,z),\label{eq:Rp}
\end{align}
as identities of rational functions, where
\begin{align*}
B(x,y)&=k_{uu}(y,0)\,k_{uv}(x,-x)+\tfrac12\,k_{uv}(y,0)\,k'_{uv}(x,-x),\\
B'(x,z)&=k'_{vv}(0,z)\,k'_{uv}(x,-x)+\tfrac12\,k'_{uv}(0,z)\,k_{uv}(x,-x).
\end{align*} The polynomials $B,B'$ depend only on $K_2$. They are independent of $m$ and of the two pure coupling channels $\ch{u;vv},\ch{v;uu}$.
\end{prop}

\begin{proof}
We treat $\ch{u;uuv}$. The other channel follows by the argument at the end of the proof.

\emph{Step 1 (composition formula).} For quadratic $P,W\in\g_2$, the symbol of $P_*[W]$ in channel $\ch{u;uuv}$ is
\begin{multline}\label{eq:T}
T(P,W)=\Sym\Bigl[2p_{uu}(x,y+z)\,w_{uv}(y,z)+p_{uv}(x,y+z)\,w'_{uv}(y,z)\Bigr]\\
+p_{uv}(x+y,z)\,w_{uu}(x,y)+2p_{vv}(x+y,z)\,w'_{uu}(x,y),
\end{multline}
where $\Sym f=\frac12\bigl(f(x,y,z)+f(y,x,z)\bigr)$. The four terms come from the only substitutions producing a $uuv$ monomial. In (I) a $u$-factor of the $uu$-part of $P$ is replaced by the $uv$-part of $W^u$ (factor $2$ because either factor may be replaced). In (II) the $v$-factor of the $uv$-part of $P$ is replaced by the $uv$-part of $W^v$. In (III) the $u$-factor of the $uv$-part of $P$ is replaced by the $uu$-part of $W^u$. In (IV) a $v$-factor of the $vv$-part of $P$ is replaced by the $uu$-part of $W^v$. In each case the replaced variable of the outer symbol becomes the sum of the two inner variables. Since $[K_2,Q_2]=(Q_2)_*[K_2]-(K_2)_*[Q_2]$, we have $S=T(Q_2,K_2)-T(K_2,Q_2)$, i.e.
\begin{align*}
S={}&\Sym\Bigl[2\bigl(q_{uu}k_{uv}-k_{uu}q_{uv}\bigr)_{\rm(I)}+\bigl(q_{uv}k'_{uv}-k_{uv}q'_{uv}\bigr)_{\rm(II)}\Bigr]\\
&+\bigl(q_{uv}k_{uu}-k_{uv}q_{uu}\bigr)_{\rm(III)}+2\bigl(q_{vv}k'_{uu}-k_{vv}q'_{uu}\bigr)_{\rm(IV)},
\end{align*}
with the arguments of \eqref{eq:T}. In (I) the first factor of each product is evaluated at $(x,y+z)$ and the second at $(y,z)$, and so on. Every term has the form
\begin{equation}\label{eq:form}
\text{const}\cdot\bigl(\hat q_\alpha\hat k_\beta-\hat k_\alpha\hat q_\beta\bigr),
\end{equation}
with an \emph{outer} channel $\alpha$ evaluated at arguments in which one variable is a sum of two cubic variables, and an \emph{inner} channel $\beta$ evaluated at those two variables.

\emph{Step 2 (telescoping).} For each term, $\Gw_\alpha+\Gw_\beta=\Gw_{\ch{u;uuv}}$ and $\GO_\alpha+\GO_\beta=\GO_{\ch{u;uuv}}$. Indeed the replaced factor contributes $-\lambda_b\sigma^4$ to $\Gw_\alpha$ ($\sigma$ the sum of the inner variables), the inner channel starts with $\lambda_b$, so $\Gw_\beta$ contributes $+\lambda_b\sigma^4$, and the remaining terms are those of $\Gw_{\ch{u;uuv}}$. For example, term (I) gives $[s^4-x^4-(y+z)^4]+[(y+z)^4-y^4+z^4]=s^4-x^4-y^4+z^4$. The same holds for $\GO$.

\emph{Step 3 (non-degenerate terms vanish on $z=-x$).} If the restriction of $\Gw_\alpha$ to $z=-x$ is not identically zero, then the term \eqref{eq:form} vanishes on $z=-x$. Indeed, on this line $\Gw_\beta=-\Gw_\alpha$ and $\GO_\beta=-\GO_\alpha$ by Step 2, and by \eqref{eq:quad}
\[
\Gw_\alpha(\hat q_\alpha\hat k_\beta-\hat k_\alpha\hat q_\beta)=\hat k_\alpha\hat k_\beta\GO_\alpha+\hat k_\alpha\Gw_\beta\hat q_\beta=\hat k_\alpha\hat k_\beta(\GO_\alpha+\GO_\beta)=0 .
\]
Since $\CC[x,y]$ is a domain, the bracket vanishes on the line.

\emph{Step 4 (degenerate terms).} Writing $(\mathrm I_1)$, $(\mathrm I_2)$ for the two halves of $\Sym(\mathrm I)$ (the second with $x,y$ interchanged), and similarly for (II), we obtain the following restrictions to $z=-x$.
\begin{center}\small
\begin{tabular}{llll}
\toprule
term & outer channel & arguments on $z=-x$ & $\Gw_\alpha$ on the line\\
\midrule
$(\mathrm I_1)$ & $\ch{u;uu}$ & $(x,y-x)$ & $2x(y-x)(x^2-xy+2y^2)\neq0$\\
$(\mathrm I_2)$ & $\ch{u;uu}$ & $(y,0)$ & $0$\\
$(\mathrm{II}_1)$ & $\ch{u;uv}$ & $(x,y-x)$ & $2(y-x)y(2x^2+x(y-x)+(y-x)^2)\neq0$\\
$(\mathrm{II}_2)$ & $\ch{u;uv}$ & $(y,0)$ & $0$\\
(III) & $\ch{u;uv}$ & $(x+y,-x)$ & $-2xy\Gamma(x,y)\neq0$\\
(IV) & $\ch{u;vv}$ & $(x+y,-x)$ & $2(x^2+xy+y^2)^2\neq0$\\
\bottomrule
\end{tabular}
\end{center}
By Step 3 only $(\mathrm I_2)$ and $(\mathrm{II}_2)$ survive. Taking the factor $\frac12$ of $\Sym$ into account,
\begin{multline}\label{eq:Rdeg}
S(x,y,-x)=\bigl[q_{uu}(y,0)k_{uv}(x,-x)-k_{uu}(y,0)q_{uv}(x,-x)\bigr]\\
+\tfrac12\bigl[q_{uv}(y,0)k'_{uv}(x,-x)-k_{uv}(y,0)q'_{uv}(x,-x)\bigr].
\end{multline}
In particular (IV) drops out, so $k_{vv}$ and $k'_{uu}$ do not appear.

\emph{Step 5 (values at the degenerate points).} We claim
\begin{equation}\label{eq:lim}
\begin{aligned}
q_{uu}(y,0)&=\tfrac m4y^{m-4}k_{uu}(y,0), & q_{uv}(y,0)&=\tfrac m4y^{m-4}k_{uv}(y,0),\\
q_{uv}(x,-x)&=\tfrac m4x^{m-4}k_{uv}(x,-x), & q'_{uv}(x,-x)&=\tfrac m4x^{m-4}k'_{uv}(x,-x).
\end{aligned}
\end{equation}
For the first identity, $\Gw_{\ch{u;uu}}(y,\varepsilon)=\varepsilon\,\alpha(y,\varepsilon)$ and $\GO_{\ch{u;uu}}(y,\varepsilon)=\varepsilon\,\beta(y,\varepsilon)$ with polynomials $\alpha,\beta$, $\alpha(y,0)=4y^3$, $\beta(y,0)=my^{m-1}$. Dividing \eqref{eq:quad} by $\varepsilon$ and setting $\varepsilon=0$ gives $4y^3q_{uu}(y,0)=my^{m-1}k_{uu}(y,0)$. The other three identities follow from the expansions
$\Gw_{\ch{u;uv}}(y,\varepsilon)=4y^3\varepsilon+O(\varepsilon^2)$, $\GO_{\ch{u;uv}}(y,\varepsilon)=my^{m-1}\varepsilon+O(\varepsilon^2)$,
$\Gw_{\ch{u;uv}}(x,-x+\varepsilon)=-4x^3\varepsilon+O(\varepsilon^2)$, $\GO_{\ch{u;uv}}(x,-x+\varepsilon)=-mx^{m-1}\varepsilon+O(\varepsilon^2)$,
$\Gw_{\ch{v;uv}}(x,-x+\varepsilon)=-4x^3\varepsilon+O(\varepsilon^2)$, $\GO_{\ch{v;uv}}(x,-x+\varepsilon)=-mx^{m-1}\varepsilon+O(\varepsilon^2)$
(in the last two we used $\chi_m(-1)^{m-1}=1$. Both $\Gw$ and $\GO$ vanish at $\varepsilon=0$). Substituting \eqref{eq:lim} into \eqref{eq:Rdeg} gives \eqref{eq:R}.

\emph{The channel $\ch{v;uvv}$.} Here $x$ has type $u$ and $y,z$ have type $v$. With $\operatorname{Sym}_{yz}$ denoting the average in $y,z$, the composition formula is
\begin{multline*}
T'(P,W)=\operatorname{Sym}_{yz}\Bigl[2p'_{vv}(x+y,z)w'_{uv}(x,y)+p'_{uv}(x+y,z)w_{uv}(x,y)\Bigr]\\
+p'_{uv}(x,y+z)w'_{vv}(y,z)+2p'_{uu}(x,y+z)w_{vv}(y,z).
\end{multline*}
On $y=-x$ the degenerate halves are the unswapped halves of the first two terms (outer arguments $(0,z)$). For the exchanged halves of these two terms and for the last two terms, respectively, the outer dispersion polynomials restrict to
\[
 2x(x+z)P'(x,z),\quad -2z(x+z)P(x,z),\quad
 -2xz\Gamma(x,-z),\quad -2(x^2-xz+z^2)^2 .
\]
All four are nonzero polynomials. Steps 2 and 3 are unchanged. The new values are $q'_{vv}(0,z)=\frac m4(-z)^{m-4}k'_{vv}(0,z)$ and $q'_{uv}(0,z)=\frac m4(-z)^{m-4}k'_{uv}(0,z)$, from
$\Gw_{\ch{v;vv}}(\varepsilon,z)=-4z^3\varepsilon+\cdots$, $\GO_{\ch{v;vv}}(\varepsilon,z)=\chi_mmz^{m-1}\varepsilon+\cdots$ and the same expansions for $\ch{v;uv}$ at $(\varepsilon,z)$. Note $-\chi_m=(-1)^m$. This gives \eqref{eq:Rp}.
\end{proof}

\begin{cor}\label{cor:B}
Suppose \eqref{eq:sys} has a $3$-approximate symmetry (for instance a symmetry) of some order $m_0\ge2$, $m_0\ne4$, with spectrum of Boussinesq type. Then $B=B'=0$. Consequently, for every $m\ge2$ and every $2$-approximate symmetry $Q_1+Q_2$ of order $m$ with spectrum of Boussinesq type, $S_{\ch{u;uuv}}$ vanishes on $z=-x$ and $S_{\ch{v;uvv}}$ on $y=-x$.
\end{cor}
\begin{proof}
Normalise $c=1$. Let $H_1+H_2+H_3$ be the $3$-approximate symmetry. Its cubic equation is $-\Gw\hat h_3+S_H+\GOH\hat k_3=0$ (Lemma \ref{lem:lin}). On $z=-x$ both $\Gw_{\ch{u;uuv}}$ and $\GOH_{\ch{u;uuv}}$ vanish, so $S_H(x,y,-x)=0$, and by \eqref{eq:R} $\frac{m_0}4(y^{m_0-4}-x^{m_0-4})B=0$ in $\CC(x,y)$. As $m_0\ne4$, $B=0$. Similarly $B'=0$. Since $B,B'$ do not depend on the order, \eqref{eq:R}--\eqref{eq:Rp} give the second statement.
\end{proof}

\begin{rem}
The factor $y^{m-4}-x^{m-4}$ in \eqref{eq:R} separates the dependence on the order from the dependence on the system. For comparison, see the classifications of second-order systems in \cite{SW04} and of odd-order hierarchies in \cite{MNW26}.
\end{rem}

%=====================================================================
\section{Proof of Theorem A}\label{sec:proofA}

For the next two lemmas and the proof of Theorem~\ref{thm:main}, fix the symmetry $H$ in that theorem. We use $\GOH$ for the dispersion polynomial of $H_1=(u_{m_0},(-1)^{m_0+1}v_{m_0})$.

\begin{lem}[Degree $\ge4$]\label{lem:N4}
For every channel $\cc$ of degree $N\ge4$, $\Gw_{\cc}$ and $\GOH_{\cc}$ are coprime.
\end{lem}
\begin{proof}
Both have the form $F_r=\alpha_0(\eta_1+\cdots+\eta_N)^r-\sum\alpha_i\eta_i^r$ with all $\alpha_i\in\{\pm1\}$, with $r=4$ and $r=m_0>1$ respectively.

We prove irreducibility in both cases. At a singular point of the projective hypersurface $F_r=0$ we have $\alpha_i\eta_i^{r-1}=\alpha_0(\sum_j\eta_j)^{r-1}$ for all $i$. If $\sum_j\eta_j=0$ all $\eta_i$ vanish, and otherwise each $\eta_i/\sum_j\eta_j$ takes one of finitely many values. So the singular locus is finite. If $F_r=GH$ with $G,H$ nonconstant, then every point of $\{G=H=0\}$ is singular, and in $\mathbb P^{N-1}$ with $N\ge4$ this set has dimension $\ge N-3\ge1$, a contradiction. The two irreducible polynomials have distinct degrees, so they are coprime.
\end{proof}

\begin{lem}[Degree $3$]\label{lem:N3}
Let $Q_1+Q_2$ be a $2$-approximate symmetry of order $k\ge2$ with spectrum of Boussinesq type, and put $E=[K,Q_1+Q_2]_3$. Then $\Gw_{\cc}\mid\hat e_{\cc}$ for all eight cubic channels.
\end{lem}
\begin{proof}
We may assume $Q_1=(u_k,(-1)^{k+1}v_k)$. By Lemma \ref{lem:step} with $N=2$ and $Q'=Q_1$, we have $[H,Q_1+Q_2]_2=0$, so Lemma \ref{lem:step}(i) applies with $N=3$ and gives $\Gw_{\cc}\hat w_{\cc}=\GOH_{\cc}\hat e_{\cc}$.

\emph{Six channels.} For $\ch{u;uuu},\ch{v;vvv},\ch{u;uvv},\ch{v;uuv},\ch{u;vvv},\ch{v;uuu}$, $\Gw_{\cc}$ is irreducible (Lemma \ref{lem:irr}) and does not divide $\GOH_{\cc}$ (Proposition \ref{prop:L1} with $m=m_0$), so it is coprime to $\GOH_{\cc}$ and divides $\hat e_{\cc}$.

\emph{Channel $\ch{u;uuv}$.} Here $\Gw=2(x+z)(y+z)\Theta$, a product of pairwise non-associate irreducibles. Since $\Theta$ divides $\GOH\hat e$ and is coprime to $\GOH$ (Lemma \ref{lem:irr} and Proposition \ref{prop:L1}), $\Theta\mid\hat e$. Next,
\[
E=[K_2,Q_2]+[K_3,Q_1],\qquad \hat e=S+\GOQ\hat k_3 ,
\]
by \eqref{eq:deg} and Lemma \ref{lem:lin}, where $S$ is the symbol of $[K_2,Q_2]$ and $\GOQ$ is built from $Q_1$. On $z=-x$, $S$ vanishes by Corollary \ref{cor:B} (applied to the $3$-approximate symmetry $H_1+H_2+H_3$ of order $m_0$), and $\GOQ$ vanishes because $Q_1$ has spectrum of Boussinesq type. Hence $(x+z)\mid\hat e$, and by the symmetry of $\hat e$ in $x,y$ also $(y+z)\mid\hat e$. Therefore $\Gw\mid\hat e$.

\emph{Channel $\ch{v;uvv}$.} The same argument with $\Gw=-2(x+y)(x+z)\Theta'$, the line $y=-x$, the $y\leftrightarrow z$ symmetry and \eqref{eq:Rp}.
\end{proof}

\begin{proof}[Proof of Theorem \ref{thm:main}]
We may assume $Q_1=(u_k,(-1)^{k+1}v_k)$. We construct $Q_3,Q_4,\dots$ inductively so that, for every $N\ge2$, $Q^{(N)}=Q_1+\cdots+Q_N$ satisfies $[K,Q^{(N)}]_d=[H,Q^{(N)}]_d=0$ for $d\le N$. For $N=2$ this is Lemma \ref{lem:step} with $Q'=Q_1$. Given $Q^{(N-1)}$, $N\ge3$, Lemma \ref{lem:step}(ii) produces $Q_N$ as soon as $\Gw_{\cc}\mid\hat e_{\cc}$ in every channel of degree $N$. For $N=3$ this is Lemma \ref{lem:N3}. For $N\ge4$ it follows from \eqref{eq:jac} and Lemma \ref{lem:N4}.

\emph{Finiteness.} The system $K$ has weight $4$, while $Q_1$ and, by uniqueness in \eqref{eq:quad}, $Q_2$ have weight $k$. Inductively, $E=[K,Q^{(N-1)}]_N$ is homogeneous of weight $k+4$ (it does not involve $H$), and $Q_N$, determined by $\hat q_{N,\cc}=\hat e_{\cc}/\Gw_{\cc}$, is homogeneous of weight $k$. By the remark on weights in \S\ref{sec:setting}, $Q_N=0$ for $N>(\max(\mu,\nu)+k)/\min(\mu,\nu)$. So $Q=\sum_NQ_N$ is a differential polynomial with $[K,Q]_N=0$ for all $N$, i.e.\ a symmetry, and $[H,Q]=0$.

\emph{Uniqueness.} By Lemma \ref{lem:inj}(b). (Alternatively, $[Q,H]=0$ also follows from Lemma \ref{lem:inj}(c).)
\end{proof}

\begin{rem}\label{rem:B3}
A relative primeness condition on the whole cubic space would be too strong here. Take $X\in\g_3$ concentrated in channel $\ch{u;uuv}$ with symbol $\hat x=2\Theta$. Then $[H_1,X]$ has symbol $-\GOH\cdot2\Theta$, which is divisible by $\Gw=2(x+z)(y+z)\Theta$ because $\GOH$ vanishes on $z=-x$ and $z=-y$, so $[H_1,X]\in\operatorname{Im}\mathrm{ad}K_1$. But $X\notin\operatorname{Im}\mathrm{ad}K_1$, since $\Gw\nmid2\Theta$. The induction above only needs the divisibility for the obstructions $\hat e_{\cc}$ that actually occur.
\end{rem}

\begin{cor}[Lifting through a finite degree]\label{cor:trunc}
Let $p\ge3$. Suppose that $K$ is homogeneous for positive weights and admits a $p$-approximate symmetry $H$ with $H_1=(u_{m_0},\chi_{m_0}v_{m_0})$, $m_0\ge2$, $m_0\ne4$. Every $2$-approximate symmetry of Boussinesq type and order $k\ge2$ extends uniquely through degree $p$. The extension is homogeneous of weight $k$ and commutes with $H$ through degree $p$.
\end{cor}
\begin{proof}
By \eqref{eq:deg}, $\bigoplus_{j>p}\g_j$ is a Lie ideal. Work in the quotient by this ideal. There $[K,H]=0$, so the Jacobi argument of Lemma~\ref{lem:step} remains valid for every $N\le p$. At degree three Corollary~\ref{cor:B} uses only $H_1+H_2+H_3$, and the coprimality arguments use only $H_1$. The induction and the weight argument in the proof of Theorem~\ref{thm:main} therefore apply up to and including degree $p$.
\end{proof}

\begin{rem}[Order independence at degree three]\label{rem:ind}
Fix the weights and two orders $m,k\ge2$ different from $4$ and restrict $K_2$ to the common linear space $U$ on which both quadratic problems with linear parts $(u_j,\chi_jv_j)$, $\chi_j=(-1)^{j+1}$, $j=m,k$, are solvable. For a fixed $K_3$, solvability at cubic degree is equivalent at the two orders by Corollary~\ref{cor:trunc}. In fact the linear spans of the coefficient conditions agree channel by channel, even before the coefficients of $K_3$ are eliminated.

To see this, let $T_j$ be the normalised $2$-approximate symmetry of order $j$ and let $E_j=[K,T_j]_3$ for $j=m,k$. Write $G_j$ for the corresponding $\GO$ in a fixed cubic channel. The bracket $[T_m,T_k]$ vanishes through degree two by Jacobi and Lemma~\ref{lem:inj}, since its linear part is zero. With $W=[T_m,T_k]_3$, Jacobi at degree three gives
\[
 \Gw\widehat W=G_m\widehat E_k-G_k\widehat E_m .
\]
By \eqref{eq:quad} and uniqueness, $K_2\mapsto (T_j)_2$ is linear on $U$. Hence both $\widehat E_j$ are quadratic in $K_2$ and linear in $K_3$ with no mixed terms. Let $V_3$ denote the allowed space of cubic parts. Treat the quadratic monomials as independent coordinates on $\operatorname{Sym}^2 U$ and the cubic coefficients as coordinates on $V_3$, so that the obstruction maps become linear on $\operatorname{Sym}^2 U\oplus V_3$. The identity continues to hold on that space by polarisation, as do \eqref{eq:R} and \eqref{eq:Rp}. If $\Gw\mid\widehat E_m$, Proposition~\ref{prop:L1} deals with every nonlinear irreducible factor of $\Gw$. In the two exceptional channels the restrictions to the common lines give $B=0$ or $B'=0$ by the argument of Corollary~\ref{cor:B}, so the linear factors also divide $\widehat E_k$. Interchanging $k,m$ proves equality of the kernels of the two linear maps given by reduction modulo $\Gw$. These kernels determine the same spaces of linear conditions. Projecting the kernels onto $\operatorname{Sym}^2 U$ gives the assertion after elimination. In weights $(2,2)$ the cubic coefficient in each channel is constant and, whenever it exists, unique since $\Gw\nmid G_j$. Thus its value on the common solution set is independent of the order.
\end{rem}

%=====================================================================
\section{The set of orders}\label{sec:orders}

\begin{lem}\label{lem:quadgcd}
For $k\ge2$ let $\GO$ correspond to $Q_1=(u_k,(-1)^{k+1}v_k)$ and set $g_{\cc}(k)=\gcd(\Gw_{\cc},\GO_{\cc})$. For $k\ne4$ the gcds are as follows, up to nonzero constants.
\begin{center}\small
\begin{tabular}{lllll}
\toprule
channel & $\ch{u;uu}$, $\ch{v;vv}$ & $\ch{u;uv}$ & $\ch{v;uv}$ & $\ch{u;vv}$, $\ch{v;uu}$\\
\midrule
$k\equiv0\pmod3$ & $\eta_1\eta_2$ & $\zeta(\xi+\zeta)$ & $\xi(\xi+\zeta)$ & $1$\\
$k\equiv2\pmod3$ & $\eta_1\eta_2$ & $\zeta(\xi+\zeta)$ & $\xi(\xi+\zeta)$ & $L$\\
$k\equiv1\pmod3$ & $\eta_1\eta_2$ & $\zeta(\xi+\zeta)$ & $\xi(\xi+\zeta)$ & $L^2$\\
\bottomrule
\end{tabular}
\end{center}
Here $L=\eta_1^2+\eta_1\eta_2+\eta_2^2$ in the relevant variables. At $k=4$ we have $\GO_{\cc}=\Gw_{\cc}$, so $g_{\cc}(4)=\Gw_{\cc}$. For $k\ne4$, $g_{\cc}(k)$ depends only on $k\bmod3$. Moreover, $g_{\cc}(k_0)\mid g_{\cc}(k_2)\mid g_{\cc}(k_1)\mid g_{\cc}(4)$ whenever $k_i\ge2$ and $k_i\equiv i\pmod3$.
\end{lem}
\begin{proof}
Write $\chi_k=(-1)^{k+1}$. Use \eqref{eq:fac2} and \eqref{eq:fac2C}. In $\ch{u;uu}$ the polynomial $\GO=(\xi_1+\xi_2)^k-\xi_1^k-\xi_2^k$ vanishes on $\xi_1=0$ and $\xi_2=0$. By the proof of Proposition \ref{prop:L1}(i) neither linear factor of $2\xi_1^2+3\xi_1\xi_2+2\xi_2^2$ divides $\GO$ (they are complex conjugate and $\GO$ is rational). In $\ch{u;uv}$ the polynomial $\GO=(\xi+\zeta)^k-\xi^k-\chi_k\zeta^k$ vanishes on $\zeta=0$ and on $\zeta=-\xi$ (as $1+\chi_k(-1)^k=0$), and by the proof of Proposition \ref{prop:L1}(iii) not on $\zeta=-w\xi$ or $\zeta=-\bar w\xi$. $\ch{v;uv}$, $\ch{v;vv}$ are symmetric to these. In $\ch{u;vv}$ we have $\GO=(\zeta_1+\zeta_2)^k-\chi_k(\zeta_1^k+\zeta_2^k)$. At $(\omega,1)$ it equals $(-1)^k(1+\omega^k+\omega^{2k})$, and $\partial_{\zeta_1}\GO(\omega,1)=k(-1)^{k-1}\omega^{k-1}(\omega^{k-1}-1)$, as in Proposition \ref{prop:L1}(iv). By homogeneity, vanishing of $\GO$ (resp.\ also of a transversal derivative) at $(\omega,1)$ means divisibility by $\zeta_1-\omega\zeta_2$ (resp.\ its square), and the conjugate factor behaves in the same way. $\ch{v;uu}$ is the same with $\GO(\omega,1)=-(1+\omega^k+\omega^{2k})$.
\end{proof}

\begin{proof}[Proof of Corollary \ref{cor:orders}]
By Theorem \ref{thm:main} and Lemma \ref{lem:inj}(a), $\mathcal O$ equals the set of $k\ge2$ for which \eqref{eq:quad} has a solution with spectrum of Boussinesq type. By \eqref{eq:quad}, this happens if and only if $\Gw_{\cc}/g_{\cc}(k)$ divides $\hat k_{\cc}$ for each $\cc$. Hence membership depends only on $g_{\cc}(k)$, i.e.\ on $k\bmod3$ for $k\ne4$. Let $\mathcal R$ be the set of residues of the $k\in\mathcal O$ with $k\ne4$. If $k\in\mathcal O$ and $g_{\cc}(k)\mid g_{\cc}(k')$ for all $\cc$, then $k'\in\mathcal O$. By the nesting in Lemma \ref{lem:quadgcd}, $0\in\mathcal R$ implies $2\in\mathcal R$, and $2\in\mathcal R$ implies $1\in\mathcal R$. Since $m_0\in\mathcal O$, $\mathcal R$ contains $m_0\bmod3$ and is therefore one of the three listed sets. In all cases $1\in\mathcal R$. As $4\in\mathcal O$ always ($Q=K$) and $4\equiv1$, we get $\mathcal O=\{k\ge2:\ k\bmod3\in\mathcal R\}$. Commutativity is Lemma \ref{lem:inj}(c).
\end{proof}

\paragraph{Why the spectrum matters.}
Consider the triangular system of weights $(2,2)$
\[
 u_t=u_4+2vv_2+v_1^2,\qquad v_t=-v_4 .
\]
Its only nonzero quadratic symbol is $k_{vv}=L$. For $Q_1=(c\,u_k,d\,v_k)$ the only equation to solve is
\[
 2L(x,y)q_{vv}(x,y)=c(x+y)^k-d(x^k+y^k).
\]
For $k=2$ the choice $(c,d)=(1,-1)$ gives $q_{vv}=1$. If $3\mid k$ and $k\ge3$, take $c=1$ and $d=(-1)^k/2$. The right-hand side vanishes at $(\omega,1)$ and $(\bar\omega,1)$ and is therefore divisible by $L$. In both cases $[K_2,Q_2]=0$, since $K_2$ and $Q_2$ have only a first component depending solely on $v$ and its derivatives. Thus $Q_1+Q_2$ is a genuine symmetry. The order-two symmetry meets the hypothesis of Theorem~\ref{thm:main}. The symmetries at positive multiples of three have a different spectral type and are outside the scope of Corollary~\ref{cor:orders}.
%=====================================================================
\section{\texorpdfstring{Proof of the spectrum restriction in Proposition \ref{prop:spec}}{Proof of the spectrum restriction}}\label{sec:spec}

The symbols of nonzero quadratic channels are homogeneous polynomials of the following degrees in the frequency variables, with a negative or nonintegral degree indicating a zero channel.
\[
\begin{aligned}
&\deg k_{uu}=4-\mu, && \deg k_{uv}=4-\nu, && \deg k_{vv}=\mu+4-2\nu,\\
&\deg k'_{uu}=\nu+4-2\mu, && \deg k'_{uv}=4-\mu, && \deg k'_{vv}=4-\nu .
\end{aligned}
\]
For nonzero symbols under \eqref{eq:weights}, $\deg k_{uv},\deg k'_{uv}\le2$ and $\deg k_{vv},\deg k'_{uu}\le3$. For $Q_1=(cu_k,dv_k)$ the relevant $\GO$'s are
\[
\GO_{\ch{u;uv}}=c(\xi+\zeta)^k-c\xi^k-d\zeta^k,\quad \GO_{\ch{v;uv}}=d(\xi+\zeta)^k-c\xi^k-d\zeta^k,
\]
\[
\GO_{\ch{u;vv}}=c(\zeta_1+\zeta_2)^k-d(\zeta_1^k+\zeta_2^k),\quad \GO_{\ch{v;uu}}=d(\xi_1+\xi_2)^k-c(\xi_1^k+\xi_2^k).
\]
Let $(c,d)\ne(0,0)$ and put $d^*=(-1)^kd$, so that the spectrum is of Boussinesq type if and only if $c+d^*=0$. With $V_k$ as in Section \ref{sec:arith} put $\delta_k=(1-V_k)/2^k$. We first look at the four channels that couple $u$ and $v$, and then combine them.

\emph{Step 1. The channel $\ch{u;uv}$.} Suppose $k_{uv}\ne0$. By \eqref{eq:quad}, $2\zeta(\xi+\zeta)(\zeta+w\xi)(\zeta+\bar w\xi)$ divides $k_{uv}\GO_{\ch{u;uv}}$, and at $\zeta=-\xi$ we have $\GO_{\ch{u;uv}}=-\xi^k(c+d^*)$. Suppose $c+d^*\ne0$. Then $\xi+\zeta$ does not divide $\GO_{\ch{u;uv}}$, so it divides $k_{uv}$. As $\deg k_{uv}\le2$, at most one of $\zeta+w\xi$, $\zeta+\bar w\xi$ divides $k_{uv}$, so at least one divides $\GO_{\ch{u;uv}}$. Evaluating at $(\xi,\zeta)=(1,-w)$, resp.\ $(1,-\bar w)$, and using $1-w=\bar w$, this means
\[
c\,\bar w^k-c=d^*w^k,\qquad\text{resp.}\qquad c\,w^k-c=d^*\bar w^k .
\]
The two equations cannot both hold. Subtracting would give $(\bar w^k-w^k)(c+d^*)=0$, hence $c+d^*=0$ by Lemma \ref{lem:arith}(a). So exactly one holds. Then $c\ne0$ (otherwise $d^*=0$ and $d=0$), and taking absolute values, with $|w|^2=2$ and $w^k+\bar w^k=V_k$,
\begin{equation}\label{eq:specA}
\Bigl|\frac{d^*}{c}\Bigr|^2=\frac{|w^k-1|^2}{2^k}=\frac{2^k-V_k+1}{2^k}=1+\delta_k .
\end{equation}
In particular, if $k_{uv}$ is a nonzero scalar multiple of $P(\xi,\zeta)$, which is prime to $\xi+\zeta$, then $c+d^*=0$. This conclusion uses neither the other channels nor \eqref{eq:weights}.

\emph{Step 2. The channel $\ch{v;uv}$.} Symmetrically, suppose $k'_{uv}\ne0$. Then $-2\xi(\xi+\zeta)(\xi+w\zeta)(\xi+\bar w\zeta)$ divides $k'_{uv}\GO_{\ch{v;uv}}$, and at $\xi=-\zeta$ we have $\GO_{\ch{v;uv}}=-(-1)^k\zeta^k(c+d^*)$. If $c+d^*\ne0$, the same argument at the points $(-w,1)$, $(-\bar w,1)$ gives $d\,\bar w^k-d=(-1)^kc\,w^k$ or the relation obtained by interchanging $w$ and $\bar w$ with $c,d$ fixed, hence $d\ne0$ and
\begin{equation}\label{eq:specB}
\Bigl|\frac{c}{d}\Bigr|^2=1+\delta_k .
\end{equation}
If $k'_{uv}$ is a nonzero scalar multiple of $P'(\xi,\zeta)$, then $c+d^*=0$.

\emph{Step 3. The channels $\ch{u;vv}$ and $\ch{v;uu}$.} Suppose $k_{vv}\ne0$. In $\ch{u;vv}$, $2L^2$ divides $k_{vv}\GO_{\ch{u;vv}}$, $L=(\zeta_1-\omega\zeta_2)(\zeta_1-\bar\omega\zeta_2)$. The swap $\zeta_1\leftrightarrow\zeta_2$ maps $\zeta_1-\omega\zeta_2$ to $-\omega(\zeta_1-\bar\omega\zeta_2)$, and $k_{vv}$ is symmetric, so both linear factors occur in $k_{vv}$ with the same multiplicity. As $\deg k_{vv}\le3$, that multiplicity is at most $1$. Hence $\zeta_1-\omega\zeta_2$ divides $\GO_{\ch{u;vv}}$. Thus evaluation at $(\omega,1)$ with $1+\omega=-\omega^2$ gives
\[
c(-1)^k\omega^{2k}=d(1+\omega^k).
\]
If $3\nmid k$ then $1+\omega^k=-\omega^{2k}$ and $c+d^*=0$. If $3\mid k$ then $d=\frac12(-1)^kc$, i.e.\ $d^*=\frac12c$. In the same way, if $k'_{uu}\ne0$, the channel $\ch{v;uu}$ gives $d(-1)^k\omega^{2k}=c(1+\omega^k)$, hence $c+d^*=0$ if $3\nmid k$ and $d^*=2c$ if $3\mid k$. None of this uses that the coefficients are real.

\emph{Step 4. Combining the channels.} Suppose that $c+d^*\ne0$. By non-triangularity, $k_{uv}\ne0$ or $k_{vv}\ne0$, and $k'_{uv}\ne0$ or $k'_{uu}\ne0$. We use that $|V_k|\le2^{(k+2)/2}$ by \eqref{eq:norm}.
\begin{itemize}
\item $k_{uv}\ne0$ and $k'_{uv}\ne0$. Multiplying \eqref{eq:specA} and \eqref{eq:specB} gives $(1+\delta_k)^2=1$. Since $1+\delta_k=|d/c|^2>0$, we have $\delta_k=0$ and hence $V_k=1$. Thus $\bar w^k-1=-w^k$ and $w^k-1=-\bar w^k$, so either relation in Step~1 gives $d^*=-c$, a contradiction.
\item $k_{uv}\ne0$ and $k'_{uv}=0$. Then $k'_{uu}\ne0$, and Step 3 gives $3\mid k$ and $d^*=2c$. By \eqref{eq:specA}, $1+\delta_k=4$, i.e.\ $V_k=1-3\cdot2^k$, which is impossible as $3\cdot2^k-1>2^{(k+2)/2}$.
\item $k_{uv}=0$ and $k'_{uv}\ne0$. Then $k_{vv}\ne0$, Step 3 gives $3\mid k$ and $d^*=\frac12c$, so $|c/d|=2$, and \eqref{eq:specB} gives the same contradiction.
\item $k_{uv}=k'_{uv}=0$. Then $k_{vv}\ne0$ and $k'_{uu}\ne0$, Step 3 gives $3\mid k$, $d^*=\frac12c$ and $d^*=2c$, so $c=d=0$, a contradiction.
\end{itemize}
Hence $d=(-1)^{k+1}c$, and $c\ne0$ because $(c,d)\ne(0,0)$. For the last statement, $k_{uv}=k'_{uv}=0$, so $k_{vv}\ne0$ and $k'_{uu}\ne0$. If $3\mid k$, Step 3 gives $d^*=\frac12c$ and $d^*=2c$, so $c=d=0$. Hence $3\nmid k$.
\qed

\begin{rem}\label{rem:spec}
(1) Over $\CC$ a single coupling channel does not fix the spectrum. With the complex coefficient $k_{uv}=(\xi+\zeta)(\zeta+\bar w\xi)$, the channel $\ch{u;uv}$ admits, for every $k\ge2$ with $k\ne4$, the spectrum with $d^*/c=(\bar w^k-1)/w^k$, which is not of Boussinesq type by Step 1 and Lemma \ref{lem:arith}(b). For $k=2$ it is $d/c=w$. Such spectra are excluded by the second coupling channel that non-triangularity provides, through \eqref{eq:specA}, \eqref{eq:specB} and Step 3. Under \eqref{eq:weights}, if $k_{uv}\ne0$ has real coefficients, the channel $\ch{u;uv}$ alone forces $c+d^*=0$. Indeed, if $c+d^*\ne0$, the factor of $k_{uv}$ besides $\xi+\zeta$ has degree at most $1$ and is real, so neither $\zeta+w\xi$ nor $\zeta+\bar w\xi$ divides $k_{uv}$. Both must therefore divide $\GO_{\ch{u;uv}}$, which contradicts Step~1.

(2) The weight conditions are needed. For $\mu=\nu=1$ the two mixed symbols may have degree $3$. The quadratic part with $k_{uv}=(\xi+\zeta)P(\xi,\zeta)$, $k'_{uv}=(\xi+\zeta)P'(\xi,\zeta)$ and all other quadratic symbols zero is non-triangular. Here $\Gw_{\ch{u;uv}}/k_{uv}=2\zeta$ and $\Gw_{\ch{v;uv}}/k'_{uv}=-2\xi$, and these divide $\GO_{\ch{u;uv}}$ and $\GO_{\ch{v;uv}}$ for every $k\ge1$ and every $(c,d)$. So \eqref{eq:quad} has a solution for every spectrum, and Proposition \ref{prop:spec} fails without \eqref{eq:weights}.

(3) We next compare our conventions with entry 4.2 of the list in \cite[\S10.4]{vdK09} (numbering of arXiv:0710.2233v2). We reverse time to match $K_1$ and write the terms through degree two as
\[
\begin{aligned}
u_t&=u_4-\tilde e\,(4uu_2+3u_1^2)-\tilde f\,(uv_2+u_1v_1+2u_2v)-\tilde g\,v^2,\\
v_t&=-v_4-\tilde h\,(4vv_2+3v_1^2)-\tilde\imath\,(2uv_2+u_1v_1+u_2v)-\tilde\jmath\,u^2,
\end{aligned}
\]
where all six parameters are constants. Van der Kamp \cite{vdK09} records $2$-approximate symmetries at the orders $m\equiv1\pmod3$, with spectrum of Boussinesq type. If $\tilde f\tilde\imath\ne0$, homogeneity forces $\mu=\nu=2$. Then $v^2$ and $u^2$ have weight $4$ while $u_t,v_t$ have weight $6$, so homogeneity requires $\tilde g=\tilde\jmath=0$. In that case its quadratic part lies in $\F$, with
\[
(a_1,a_2,a_3,e;\ b_1,f,b_2,b_3)=(-3\tilde e,\,-2\tilde f,\,0,\,0;\ 0,\,0,\,-\tilde\imath,\,-3\tilde h),
\]
so these systems, with arbitrary derivative-free cubic terms, give exactly $\mathcal C_0$. In the two pure coupling channels the dispersion polynomials are $2L^2$ and $-2L^2$, respectively. A nonzero constant symbol therefore requires $L^2\mid g_{\cc}(m)$ for Boussinesq-type spectra, equivalently $m\equiv1\pmod3$ for $m\ge2$ by Lemma~\ref{lem:quadgcd}. With $\tilde f\tilde\imath\ne0$ and $\tilde g=\tilde\jmath=0$, neither restriction occurs. If $\tilde f\tilde\imath\ne0$ and $(\tilde g,\tilde\jmath)\ne(0,0)$, the system is inhomogeneous. When $\tilde f\tilde\imath=0$, homogeneous examples with nonzero constant coupling symbols include
\[
u_t=u_4-\tilde e(4uu_2+3u_1^2)-\tilde g\,v^2,\quad v_t=-v_4-\tilde\imath(2uv_2+u_1v_1+u_2v)\qquad(\mu,\nu)=(2,3),
\]
and $u_t=u_4-\tilde g\,v^2$, $v_t=-v_4-\tilde\jmath\,u^2$ with $(\mu,\nu)=(4,4)$. Both satisfy \eqref{eq:weights} and are non-triangular when $\tilde g\tilde\imath\ne0$, resp.\ $\tilde g\tilde\jmath\ne0$. They are not of the form treated in Theorem \ref{thm:C}, since one or both cross terms of type $u_iv_j$ are missing. Under the respective nonvanishing assumptions their spectrum is of Boussinesq type by Proposition~\ref{prop:spec}. Lemma \ref{lem:quadgcd}, applied to the constant symbols $k_{vv}=-\tilde g$ and $k'_{uu}=-\tilde\jmath$, then shows that their $2$-approximate symmetries of order $k\ge2$ exist exactly for $k\equiv1\pmod3$. Proposition~\ref{prop:vdK} treats the third degree without assuming homogeneity.
\end{rem}

\begin{proof}[Proof of Corollary \ref{cor:one}]
Let $H$ be a nontrivial homogeneous symmetry. By Lemma \ref{lem:inj}(a) its linear part is $(au_{m_0},bv_{m_0})\ne0$, with $m_0\ge2$, $m_0\ne4$ by the definition of nontrivial. By Proposition \ref{prop:spec} applied to $H_1+H_2$, $a\ne0$ and $b=(-1)^{m_0+1}a$. Rescale to $a=1$. By Proposition \ref{prop:spec} again, every $2$-approximate symmetry of order $k\ge2$ has spectrum of Boussinesq type, so Theorem \ref{thm:main} applies to it, and Corollary \ref{cor:orders} gives infinitely many orders.
\end{proof}

%=====================================================================
\section{\texorpdfstring{Weights $(2,2)$ at the quadratic level}{Weights (2,2) at the quadratic level}}\label{sec:quad22}

In this section $\mu=\nu=2$. We first apply Theorem \ref{thm:main} to the Boussinesq fourth flow, then describe the quadratic parts that admit $2$-approximate symmetries, and finally prove the quadratic part of Theorem \ref{thm:C}.

\begin{example}[Boussinesq fourth flow]\label{ex:bq}
The system \eqref{eq:bq} has the symmetry $H=S_0$ of order $m_0=2$ with linear part $(u_2,-v_2)$, so Theorem \ref{thm:main} applies. By \eqref{eq:Fsym} and \eqref{eq:bqpar}, $k_{vv}=L(\zeta_1,\zeta_2)$ and $k'_{uu}=L(\xi_1,\xi_2)$, so by Lemma \ref{lem:quadgcd} the quadratic equation fails exactly for $3\mid k$ ($2L^2\nmid L$). Hence $\mathcal O=\{k\ge2:\ 3\nmid k\}$ and $\mathcal R=\{1,2\}$. Proposition~\ref{prop:spec} excludes other spectra.
\end{example}

\begin{example}[Quadratic parts with a $2$-approximate symmetry]\label{ex:w22}
Let $\mu=\nu=2$, so all nonzero quadratic symbols have degree $2$. Suppose $K_2$ admits a $2$-approximate symmetry of some order $k\ge2$, $k\ne4$, with spectrum of Boussinesq type. By Lemma \ref{lem:quadgcd},
\begin{align*}
K^u_2&=a_1\bigl(\tfrac43uu_2+u_1^2\bigr)+a_2\bigl(u_2v+\tfrac12u_1v_1+\tfrac12uv_2\bigr)+(\text{terms }v_iv_j),\\
K^v_2&=(\text{terms }u_iu_j)+b_2\bigl(u_2v+u_1v_1+2uv_2\bigr)+b_3\bigl(\tfrac43vv_2+v_1^2\bigr),
\end{align*}
i.e.\ $k_{uu}=\frac{a_1}3(2\xi_1^2+3\xi_1\xi_2+2\xi_2^2)$, $k_{uv}=\frac{a_2}2(2\xi^2+\xi\zeta+\zeta^2)$, $k'_{uv}=b_2(\xi^2+\xi\zeta+2\zeta^2)$, $k'_{vv}=\frac{b_3}3(2\zeta_1^2+3\zeta_1\zeta_2+2\zeta_2^2)$. Then
\[
B=\tfrac13\,\Phi\,x^2y^2,\quad \Phi=a_2(2a_1+3b_2);\qquad B'=\tfrac13\,\Phi'\,x^2z^2,\quad \Phi'=b_2(3a_2+4b_3).
\]
By Corollary \ref{cor:B}, a system of this form with $\Phi\ne0$ or $\Phi'\neq0$ has no $3$-approximate symmetry, hence no symmetry, of any order $m_0\ge2$, $m_0\ne4$, whatever its cubic terms. This holds although it has $2$-approximate symmetries of infinitely many orders. Here no assumption on the spectrum is needed. Indeed $\Phi\ne0$ implies $a_2\ne0$, so $k_{uv}$ is a nonzero scalar multiple of $P$, and Step 1 of the proof of Proposition \ref{prop:spec} shows that every $2$-approximate symmetry of order $k\ge2$ has spectrum of Boussinesq type. For $\Phi'\ne0$ use $b_2\ne0$ and Step 2. For Example \ref{ex:bq}, $(a_1,a_2,b_2,b_3)=(3,-4,-2,3)$ and $\Phi=\Phi'=0$.
\end{example}

\begin{lem}\label{lem:F}
Let $\mu=\nu=2$ and suppose $K_2$ admits a $2$-approximate symmetry of order $k\ge2$, $k\neq4$, with spectrum of Boussinesq type. If $k\equiv1\pmod3$, then $K_2\in\F$. If $k\equiv2\pmod 3$, then $K_2\in\F$ and $e=f=0$.
\end{lem}
\begin{proof}
The form of the $\ch{u;uu}$, $\ch{u;uv}$, $\ch{v;uv}$, $\ch{v;vv}$ parts is Example~\ref{ex:w22}. As $\GO_{\cc}/g_{\cc}$ and $\Gw_{\cc}/g_{\cc}$ are coprime ($g_{\cc}$ the gcd), the quadratic equation in channel $\cc$ is solvable if and only if $\Gw_{\cc}/g_{\cc}$ divides $\hat k_{\cc}$. In $\ch{u;vv}$ we have $\Gw=(\zeta_1+\zeta_2)^4+\zeta_1^4+\zeta_2^4=2L^2$. For $k\equiv1$, $g=L^2$ and there is no condition, so $K^u_2$ may contain $vv_2$ and $v_1^2$ with arbitrary coefficients, which is $a_3(2vv_2+v_1^2)+e\,v_1^2$. For $k\equiv2$, $g=L$, so $L$ must divide the quadratic form $k_{vv}$, i.e.\ $k_{vv}$ is a multiple of $L$ and $e=0$. The channel $\ch{v;uu}$ is the same with $u,v$ exchanged.
\end{proof}

More explicitly, $k\equiv2\pmod3$ requires $e=f=0$, while $3\mid k$ requires $e=f=a_3=b_1=0$. These conditions follow from the last column of Lemma~\ref{lem:quadgcd}.

\begin{lem}\label{lem:quad}
Let \eqref{eq:sys22} be in class $\mathcal C$ and let $Q_1+Q_2$ be a $2$-approximate symmetry of order $m\ge1$, $Q_1=(c\,u_m,d\,v_m)$. Then $c\ne0$ and $d=(-1)^{m+1}c$. The $\ch{u;uu}$ and $\ch{v;uu}$ symbols of $Q_2$ are
\begin{equation}\label{eq:quu}
q_{uu}=\frac{c\,a_1}{6}\,\frac{\gamma_m(\xi_1,\xi_2)}{\xi_1\xi_2},\qquad q'_{uu}=0 .
\end{equation}
Conversely, if the system is in class $\mathcal C_0$, then for every $m\ge1$ and $c\ne0$ there is a $2$-approximate symmetry with $Q_1=(c\,u_m,(-1)^{m+1}c\,v_m)$.
\end{lem}

\begin{proof}
\emph{Channel $\ch{u;uv}$.} Here $\Gw=2\zeta(\xi+\zeta)P(\xi,\zeta)$ (see \eqref{eq:fac2}) and $\GO=c(\xi+\zeta)^m-c\,\xi^m-d\,\zeta^m$. The quadratic equation reads $2\zeta(\xi+\zeta)P\,q_{uv}=\frac{a_2}2P\,\GO$, so $4\zeta(\xi+\zeta)q_{uv}=a_2\GO$. Since $a_2\ne0$, $\xi+\zeta$ divides $\GO$. At $\xi=-\zeta$ we get $-c(-\zeta)^m-d\zeta^m=0$, i.e.\ $d=(-1)^{m+1}c$. As $Q_1\neq0$, this forces $c\ne0$.

\emph{Channels $\ch{u;uu}$, $\ch{v;uu}$.} $\Gw_{\ch{u;uu}}=\gamma_4(\xi_1,\xi_2)=2\xi_1\xi_2\Gamma$ and $\GO_{\ch{u;uu}}=c\,\gamma_m$, so $q_{uu}=k_{uu}\GO/\Gw$ is \eqref{eq:quu}. In $\ch{v;uu}$, $k'_{uu}=0$ and $\Gw\ne0$, so $q'_{uu}=0$.

\emph{Converse.} Let $d=(-1)^{m+1}c$. We show that $\Gw_{\cc}$ divides $\hat k_{\cc}\GO_{\cc}$ in each channel. Then $\hat q_{\cc}=\hat k_{\cc}\GO_{\cc}/\Gw_{\cc}$ defines $Q_2$.
\begin{itemize}
\item In $\ch{u;uu}$ and $\ch{v;vv}$ we have $\Gw=\pm2\eta_1\eta_2\Gamma$, $\hat k\propto\Gamma$ and $\GO\propto\gamma_m$, and $\eta_1\eta_2$ divides $\gamma_m$ for $m\ge1$.
\item In $\ch{u;uv}$ the polynomial $\GO$ vanishes at $\zeta=0$ and, by the choice of $d$, at $\xi=-\zeta$.
\item In $\ch{v;uv}$ we have $\Gw=-2\xi(\xi+\zeta)P'$, $\hat k=b_2P'$, and $\GO=d(\xi+\zeta)^m-c\,\xi^m-d\,\zeta^m$ vanishes at $\xi=0$ and at $\zeta=-\xi$.
\item In $\ch{u;vv}$ and $\ch{v;uu}$ we have $\hat k=0$.
\end{itemize}
\end{proof}

%=====================================================================
\section{Proof of Theorem C}\label{sec:proofC}

We prove Theorem~\ref{thm:C} for systems in class $\mathcal C$. Lemma~\ref{lem:quad} settles the quadratic equations. For $a_1\ne0$, Proposition~\ref{prop:uuu} obstructs the cubic equation in channel $\ch{u;uuu}$ at every order $m\ge2$, $m\ne4$. For $a_1=0$ we use Proposition~\ref{prop:L2} in channel $\ch{u;uuv}$. Proposition~\ref{prop:uuu} and Lemma~\ref{lem:missing} below hold under their own, more general hypotheses.

\subsection{\texorpdfstring{The channel $\ch{u;uuu}$}{The channel u;uuu}}\label{sec:uuu}

In the cubic channel $\ch{u;uuu}$ we have $\Gw=C_1:=s^4-x^4-y^4-z^4$ and $\GO=c\,G_m$ with $G_m:=s^m-x^m-y^m-z^m$. $C_1$ is irreducible (Lemma~\ref{lem:irr}), and for $m\ge2$, $m\ne4$, it does not divide $G_m$ (Proposition~\ref{prop:L1}(i)). Put
\[
\sigma_1=s,\quad \sigma_2=xy+yz+zx,\quad \sigma_3=xyz,\qquad F_3=2\sigma_1^3-\sigma_1\sigma_2+3\sigma_3 .
\]
For a function $f(x,y,z)$ symmetric in its last two arguments let $\Symc f=\frac13\bigl(f(x,y,z)+f(y,z,x)+f(z,x,y)\bigr)$.

\begin{prop}\label{prop:uuu}
Let \eqref{eq:sys22} have weights $(2,2)$. Suppose that $K^v_2$ contains no terms $u_iu_j$ and that the $\ch{u;uu}$ part of $K^u_2$ is $a_1(\frac43uu_2+u_1^2)$ with $a_1\ne0$. Let $Q_1+Q_2+Q_3$ be a $3$-approximate symmetry of order $m\ge2$, $m\ne4$, with $Q_1=(c\,u_m,d\,v_m)$. Then $c=0$.
\end{prop}

\begin{proof}
Suppose $c\ne0$.

\emph{Step 1 (the cubic equation).} The degree-$3$ part of $[K,Q]=0$ is $[K_1,Q_3]+[K_2,Q_2]+[K_3,Q_1]=0$. Let $\kappa$ be the coefficient of $u^3$ in $K^u_3$. Its symbol in $\ch{u;uuu}$ is the constant $\kappa$. Let $S$ be the $\ch{u;uuu}$ symbol of $[K_2,Q_2]$. Then, in this channel,
\begin{equation}\label{C:eq:cub}
-C_1\,\hat q_3+S+c\,\kappa\,G_m=0,\qquad\text{so}\qquad C_1\mid S+c\,\kappa\,G_m .
\end{equation}

\emph{Step 2 (the composition).} For $P,W\in\g_2$ the $\ch{u;uuu}$ symbol of $P_*[W]$ is
\[
\Symc\Bigl[2\,p_{uu}(x,y+z)\,w_{uu}(y,z)+p_{uv}(x,y+z)\,w'_{uu}(y,z)\Bigr].
\]
Indeed, a monomial $uuu$ arises from $P^u$ in only two ways. Either one factor of a $uu$-monomial is replaced by the $uu$-part of $W^u$ (factor $2$ because either factor), or the $v$-factor of a $uv$-monomial is replaced by the $uu$-part of $W^v$. The replaced variable becomes the sum of the two inner variables. By hypothesis $k'_{uu}=0$, and $q'_{uu}=0$ by the quadratic equation in $\ch{v;uu}$. So the second term does not contribute to $S=T(Q_2,K_2)-T(K_2,Q_2)$, where $T(P,W)$ denotes the displayed symbol. Moreover $k_{uu}=\frac{a_1}3\Gamma=\frac{a_1}{6}\frac{\gamma_4}{\xi_1\xi_2}$, and the quadratic equation in $\ch{u;uu}$ gives $q_{uu}=\frac{c\,a_1}{6}\frac{\gamma_m}{\xi_1\xi_2}$, as in Lemma \ref{lem:quad}. Hence
\[
S=\frac{c\,a_1^2}{18}\,\Symc\left[\frac{\gamma_m(x,y+z)\,\gamma_4(y,z)-\gamma_4(x,y+z)\,\gamma_m(y,z)}{x\,yz\,(y+z)}\right].
\]

\emph{Step 3 (telescoping).} Identically $\gamma_m(x,y+z)+\gamma_m(y,z)=G_m$ and $\gamma_4(x,y+z)+\gamma_4(y,z)=C_1$. Hence the numerator equals $G_m\,\gamma_4(y,z)-C_1\,\gamma_m(y,z)$, and
\begin{equation}\label{C:eq:S}
S=\frac{c\,a_1^2}{9}\,G_m\,\Upsilon-\frac{c\,a_1^2}{18}\,C_1\,\Psi_m,\qquad
\Upsilon=\Symc\frac{\Gamma(y,z)}{x(y+z)},\quad \Psi_m=\Symc\frac{\gamma_m(y,z)}{xyz(y+z)} ,
\end{equation}
where we used $\gamma_4(y,z)=2yz\Gamma(y,z)$.

\emph{Step 4 ($\Upsilon$ modulo $C_1$).} We claim
\begin{equation}\label{C:eq:Phi}
\Upsilon=-\frac{F_3}{3\sigma_3}+\frac{C_1}{6\sigma_3}\left(\frac1{y+z}+\frac1{z+x}+\frac1{x+y}\right).
\end{equation}
Consider the term of $\Upsilon$ with $x$ outside, $\frac{\Gamma(y,z)}{x(y+z)}=\frac{yz\,\Gamma(y,z)}{\sigma_3(y+z)}$. We have
\[
yz\,\Gamma(y,z)+x(y+z)\,\Gamma(x,y+z)=\tfrac12\gamma_4(y,z)+\tfrac12\gamma_4(x,y+z)=\tfrac12C_1,
\]
so
\[
\frac{\Gamma(y,z)}{x(y+z)}=-\frac{x\,\Gamma(x,s-x)}{\sigma_3}+\frac{C_1}{2\sigma_3(y+z)} .
\]
Moreover $\Gamma(x,s-x)=x^2-xs+2s^2$. Summing over the three cyclic positions gives $\sum x\,\Gamma(x,s-x)=\sum x^3-s\sum x^2+2s^3=F_3$, and \eqref{C:eq:Phi} follows.

\emph{Step 5 (conclusion).} By \eqref{C:eq:S} and \eqref{C:eq:Phi},
\[
S+c\,\kappa\,G_m=-\frac{c}{27\,\sigma_3}\,G_m\bigl(a_1^2F_3-27\kappa \sigma_3\bigr)+C_1R ,
\]
where $R$ is a rational function whose denominator divides $54\,\sigma_3(x+y)(y+z)(z+x)$. Multiply by $E=54\,\sigma_3(x+y)(y+z)(z+x)$. Then $E(S+c\kappa G_m)$ is divisible by $C_1$ by \eqref{C:eq:cub}, and $E\,C_1R$ is a polynomial multiple of $C_1$. Therefore $C_1$ divides
\[
2c\,(x+y)(y+z)(z+x)\,G_m\,M,\qquad M:=a_1^2F_3-27\kappa \sigma_3 .
\]
$C_1$ is irreducible of degree $4$, so it does not divide the linear forms. It does not divide $G_m$, and $c\ne0$. Hence $C_1\mid M$. Since $\deg M=3<4$, this forces $M=0$. But $M(1,0,0)=2a_1^2\ne0$. This contradiction proves $c=0$.
\end{proof}

\begin{rem}\label{rem:scalar}
The argument in the $\ch{u;uuu}$ channel uses only $\mu=2$ and $k'_{uu}=0$ in addition to the prescribed $k_{uu}$. In particular the scalar equation $u_t=u_4+a_1(\frac43uu_2+u_1^2)+\kappa u^3$ admits $2$-approximate symmetries of every positive order. It has no nontrivial $3$-approximate symmetry unless $a_1=\kappa=0$. Indeed, the identity $M=0$ in Step~5 first gives $a_1=0$ and then $\kappa=0$. Compare the scalar classification in \cite{SW98,MNW08}. For \eqref{eq:bq}, the nonzero $k'_{uu}$ supplies the second term in Step~2, so the scalar obstruction no longer applies.
\end{rem}

\subsection{End of the proof}\label{C:sec:proof}
\begin{proof}[Proof of Theorem C]
\emph{(i)} Let $Q_1+Q_2+Q_3$ be a $3$-approximate symmetry of order $m\ge2$, $m\ne4$. By Lemma \ref{lem:quad}, $c\ne0$ and $d=(-1)^{m+1}c$. Normalise $c=1$.

\emph{Case $a_1\ne0$.} Proposition \ref{prop:uuu} applies, because $K^v_2$ has no $u_iu_j$ terms, and gives $c=0$. This is a contradiction.

\emph{Case $a_1=0$.} We use the channel $\ch{u;uuv}$. There $\Gw=2(x+z)(y+z)\Theta$ and $\GO=s^m-x^m-y^m-\chi_mz^m$ with $\chi_m=(-1)^{m+1}$, and both vanish on the line $z=-x$ (\S\ref{sec:cubic}). The cubic equation $-\Gw\hat q_3+S+\GO\hat k_3=0$ in this channel (now $S$ is the $\ch{u;uuv}$ symbol of $[K_2,Q_2]$) therefore gives $S(x,y,-x)=0$. By Proposition~\ref{prop:L2} and \eqref{eq:R},
\[
S(x,y,-x)=\tfrac m4\bigl(y^{m-4}-x^{m-4}\bigr)B(x,y),\qquad B=k_{uu}(y,0)\,k_{uv}(x,-x)+\tfrac12k_{uv}(y,0)\,k'_{uv}(x,-x).
\]
This formula holds for every quadratic part admitting the $2$-approximate symmetry, and the channels $\ch{u;vv}$, $\ch{v;uu}$ do not enter. By \eqref{eq:Fsym} with $a_1=0$, $k_{uu}=0$, $k_{uv}(y,0)=a_2y^2$ and $k'_{uv}(x,-x)=2b_2x^2$, so $B=a_2b_2x^2y^2\ne0$. As $m\ne4$, $S(x,y,-x)\ne0$. This is a contradiction.

\emph{(ii)} $K$ is homogeneous, so $[K,\cdot\,]$ raises weight by four and each homogeneous component of a symmetry is a symmetry. Let $Q\ne0$ be a homogeneous symmetry. By Lemma~\ref{lem:inj} its linear part is $(c\,u_m,d\,v_m)\ne0$ for some $m\ge0$, and $Q$ is the unique symmetry with this linear part. By (i), $m\in\{0,1,4\}$.
\begin{itemize}
\item For $m=0$, in $\ch{u;uv}$, $\GO=-d$ and the quadratic equation gives $4\zeta(\xi+\zeta)q_{uv}=-a_2d$, so $d=0$ by degree. In $\ch{v;uv}$, $\Gw=-2\xi(\xi+\zeta)P'$ and $\GO=-c$, so $2\xi(\xi+\zeta)q'_{uv}=b_2c$ and $c=0$. This contradicts $(c,d)\ne(0,0)$.
\item For $m=1$, by Lemma \ref{lem:quad}, $d=c$. Since $(u_1,v_1)$ is a symmetry with linear part $(u_1,v_1)$, uniqueness gives $Q=c\,(u_1,v_1)$.
\item For $m=4$, by Lemma \ref{lem:quad}, $d=-c$, so $Q=c\,K$.
\end{itemize}

\emph{(iii)} Existence for every $m\ge1$ is the converse part of Lemma \ref{lem:quad}. By the first part of Lemma \ref{lem:quad}, the linear part of every $2$-approximate symmetry of order $m$ is a nonzero multiple of $(u_m,(-1)^{m+1}v_m)$. If $Q$, $Q'$ are two of them, with linear parts $c$ and $c'$ times this one, then $c'Q-cQ'$ has zero linear part and therefore vanishes by Lemma~\ref{lem:inj}(b). So the $2$-approximate symmetry is unique up to a constant factor.
\end{proof}

\subsection{A necessary coupling condition}

We return to \eqref{eq:sys} and impose neither homogeneity nor membership in $\mathcal C$ in the following argument. Let $Q_1+Q_2+Q_3$ be a $3$-approximate symmetry. We record a consequence of the telescoping identities used in Section~\ref{sec:cubic}. Let $F$ be the nonlinear irreducible factor in the cubic table for a channel $\cc$. Work in $\operatorname{Frac}(\CC[x,y,z]/(F))$. Each outer quadratic dispersion polynomial appearing in a composition is a nonzero product of linear forms in $x,y,z$ over $\CC$, so remains nonzero in this field. Since $\Gw_\alpha+\Gw_\beta=\Gw_{\cc}=0$ there, the quadratic equation gives
\begin{equation}\label{eq:ratio}
 \hat q_\alpha\hat k_\beta-\hat k_\alpha\hat q_\beta
   =\GO_{\cc}\,\frac{\hat k_\alpha\hat k_\beta}{\Gw_\alpha}.
\end{equation}
Let $R_{\cc}$ be the sum of the fractions $\hat k_\alpha\hat k_\beta/\Gw_\alpha$ with the multiplicities and averages of the composition formula for $[K_2,Q_2]$. Thus the symbol of this bracket is $S_{\cc}=\GO_{\cc} R_{\cc}$ in the fraction field. Whenever $\GO_{\cc}\ne0$ in this field, the degree-three equation implies
\begin{equation}\label{eq:restrict}
 R_{\cc}=-\hat k_{3,\cc} .
\end{equation}
The right-hand side is the image of a polynomial. This argument needs only the quadratic and cubic equations. In particular it works for a sum of diagonal linear terms if $\GO$ is defined by linearity.

\begin{lem}\label{lem:missing}
Suppose $K$ is homogeneous with $\mu=2$ and has a $3$-approximate symmetry of Boussinesq type of order $m\ge2$, $m\ne4$. If $k'_{uu}=0$ then $k'_{uv}=0$. Interchanging the fields and reversing time gives the counterpart for $\nu=2$.
\end{lem}
\begin{proof}
By Lemma~\ref{lem:quadgcd} and the symbol degrees, $k_{uu}=a_1\Gamma/3$ and $k'_{uv}=b_2P'$. In channel $\ch{v;uuv}$, $F=C_3'$ and Proposition~\ref{prop:L1} allows us to use \eqref{eq:restrict}. The cubic symbol is a constant $\kappa$, since the total derivative order is $4-2\mu=0$. Write $p=x+y$, $r=xy$. The composition rule is \eqref{eq:T} with the outer output changed to $v$. Because $k'_{uu}=0$, only terms (II) and (III) remain, and they give
\begin{align*}
R_{\ch{v;uuv}}
&=\Sym\frac{k'_{uv}(x,y+z)k'_{uv}(y,z)}{-2xsP'(x,y+z)}
    +\frac{k'_{uv}(p,z)k_{uu}(x,y)}{-2psP'(p,z)}\\
&=-\frac{b_2^2}{4rs}\bigl[yP'(y,z)+xP'(x,z)\bigr]
    -\frac{a_1b_2}{6ps}\Gamma(x,y).
\end{align*}
Consequently $C_3'$ divides
\[
 \kappa prs-\tfrac14 b_2^2p\bigl[yP'(y,z)+xP'(x,z)\bigr]
              -\tfrac16a_1b_2r\Gamma(x,y).
\]
The displayed polynomial has degree at most three, whereas $C_3'$ has degree four. It therefore vanishes identically. Its value at $(1,0,-1)$ is $-b_2^2/2$, so $b_2=0$. This evaluation is made after clearing denominators.
\end{proof}

%=====================================================================
\section{Proof of Theorem B}\label{sec:proofB}

We first show that a nontrivial $3$-approximate symmetry forces the two pure coupling symbols to be nonzero multiples of $L$. This makes order $2$ available by Corollary~\ref{cor:trunc}. Four coefficient identities at that order reduce the quadratic part to two families. The equation of degree $4$ then excludes one family, and the equation of degree $3$ determines the cubic part in the other.

\subsection{The pure coupling symbols}\label{B:sec:cubic}

\begin{prop}\label{B:prop:cub}
Suppose that the quadratic part of \eqref{eq:sys22} is non-triangular and that the system has a $3$-approximate symmetry of order $m\ge2$, $m\ne4$, with spectrum of Boussinesq type. Then $K_2\in\F$ and
\[
a_3b_1\ne0,\qquad e=f=0 .
\]
\end{prop}
\begin{proof}
Write $Q_1+Q_2+Q_3$ for the approximate symmetry and normalise its linear part to $(u_m,\chi_m v_m)$. By Lemma~\ref{lem:quadgcd} the four symbols $k_{uu},k_{uv},k'_{uv},k'_{vv}$ have the form in \eqref{eq:Fsym}. The other two symbols are symmetric quadratic forms in the span of $L(a,b)$ and $ab$. Thus $K_2\in\F$. Non-triangularity and Lemma~\ref{lem:missing}, including its counterpart under interchange of $u$ and $v$, give
\[
(a_3,e)\ne(0,0),\qquad (b_1,f)\ne(0,0).
\]
Also $a_2(2a_1+3b_2)=0$ by Corollary~\ref{cor:B} and Example~\ref{ex:w22}.

Consider the channel $\cc=\ch{u;uuv}$ in the fraction field of the integral domain $\CC[x,y,z]/(\Theta)$ (Lemma~\ref{lem:irr}). Here $\Gw_{\cc}=0$ and $\GO_{\cc}\ne0$ by Proposition~\ref{prop:L1}. Write $\kappa$ for the coefficient of $u^2v$ in $K^u_3$. The cubic equation gives $S_{\cc}/\GO_{\cc}=-\kappa$, where $S_{\cc}$ is the symbol of $[K_2,Q_2]$. For each pair of outer and inner channels in \eqref{eq:T}, the telescoping identities in the proof of Proposition~\ref{prop:L2} give
\[
\frac{\hat q_\alpha\hat k_\beta-\hat k_\alpha\hat q_\beta}{\GO_{\cc}}
=\frac{\hat k_\alpha\hat k_\beta}{\Gw_\alpha}.
\]
Indeed, $\Gw_\beta=-\Gw_\alpha$ and $\GO_\alpha+\GO_\beta=\GO_{\cc}$. The quadratic equation \eqref{eq:quad} applies, since each outer $\Gw_\alpha$ is a product of linear forms over $\CC$ by \eqref{eq:fac2}, and hence is nonzero modulo $\Theta$.

Put $p=x+y$, $r=xy$, $\ell=L(x,y)=p^2-r$ and $s=p+z$. By \eqref{eq:Fsym} and \eqref{eq:fac2}, the four terms of \eqref{eq:T}, with the same multiplicities and symmetrisation, contribute to $S_{\cc}/\GO_{\cc}$ the quantities
\[
a_1a_2 A,\qquad a_2b_2 B_0,\qquad a_1a_2 C,\qquad
\frac{(a_3L(p,z)+epz)(b_1\ell+fr)}{L(p,z)^2},
\]
where
\[
A=\Sym\frac{P(y,z)}{6x(y+z)},\qquad
B_0=\Sym\frac{P'(y,z)}{4s(y+z)},\qquad
C=\frac{\Gamma(x,y)}{12zs}.
\]
For example, the first term before symmetrisation is
$2k_{uu}(x,y+z)k_{uv}(y,z)/\Gw_{\ch{u;uu}}(x,y+z)$.
Putting the three fractions over a common denominator gives the identity
\[
B_0-\tfrac32(A+C)
=\tfrac58-\frac{(xy+xz+yz)\Theta}{8xyzs}.
\]
Since $a_1a_2=-3a_2b_2/2$, the first three contributions sum to $5a_2b_2/8$ on $\Theta=0$. The fourth contribution must therefore be constant as well.

Now $\Theta=L(p,z)+\ell$, so for some constant $h$ we have
\[
\Theta\mid (-a_3\ell+epz)(b_1\ell+fr)-h\ell^2 .
\]
The polynomial on the right has degree at most one in $z$, whereas $\Theta$ is monic of degree two in $z$. Thus the polynomial vanishes identically. Its coefficient of $z$ gives $ep(b_1\ell+fr)=0$, whence $e=0$ since $k'_{uu}=b_1\ell+fr\ne0$. It follows that $a_3\ne0$, and the constant term gives $-a_3(b_1\ell+fr)=h\ell$. Since $\ell$ and $r$ are linearly independent, $f=0$ and therefore $b_1\ne0$.
\end{proof}

\subsection{The two families}\label{B:sec:solve}

\begin{lem}\label{B:lem:solve}
Over $\RR$ or $\CC$, the non-triangular quadratic parts for which some choice of $K_3$ satisfies the hypotheses of Proposition~\ref{B:prop:cub} are exactly the following two families.
\begin{enumerate}
\item[(I)] $a_2b_2\ne0$ and
\begin{equation}\label{B:eq:famI}
a_1=-\tfrac32b_2,\quad b_3=-\tfrac34a_2,\quad b_1=-\frac{b_2^2}{a_2},\quad a_3=-\frac{a_2^2}{8b_2},\quad e=f=0 .
\end{equation}
\item[(II)] $a_3b_1\ne0$ and $a_1=a_2=b_2=b_3=e=f=0$.
\end{enumerate}
\end{lem}
\begin{proof}
By Proposition~\ref{B:prop:cub}, $e=f=0$ and $a_3b_1\ne0$. For $Q_1=(u_2,-v_2)$ the quadratic equation \eqref{eq:quad} with \eqref{eq:Fsym} gives
\[
Q_2=\left(\tfrac{a_1}{3}u^2+\tfrac{a_2}{2}uv+a_3v^2,\
 b_1u^2+b_2uv+\tfrac{b_3}{3}v^2\right).
\]
By Corollary~\ref{cor:trunc}, $Q_1+Q_2$ extends through degree $3$. Its degree-$3$ term vanishes by weight, since each component has weight $4$ and a cubic monomial has weight at least $6$. Consequently
\[
T+[K_3,Q_1]=0,\qquad T=[K_2,Q_2].
\]

We need only the terms involving $u$ alone and those involving $v$ alone. Set all $v_i=0$, and denote the resulting components of $K_2$ and $Q_2$ by
\[
U=a_1(\tfrac43uu_2+u_1^2),\quad V=b_1(2uu_2+u_1^2),\quad
A=\tfrac{a_1}{3}u^2,\quad B=b_1u^2.
\]
Taking the Fr\'echet derivatives before making the substitution gives
\begin{align*}
T^u\big|_{v_i=0}
&=\tfrac{2a_1}{3}uU+\tfrac{a_2}{2}uV
 -a_1\bigl[\tfrac43(Au_2+uD^2A)+2u_1DA\bigr]\\
&\qquad -a_2\bigl[u_2B+\tfrac12u_1DB+\tfrac12uD^2B\bigr],\\
T^v\big|_{v_i=0}
&=2b_1uU+b_2uV-2b_1(Au_2+uD^2A+u_1DA)\\
&\qquad -b_2(u_2B+u_1DB+2uD^2B).
\end{align*}
Writing $[M]$ for coefficient extraction and using $D^2(u^2)=2uu_2+2u_1^2$ yields
\begin{align*}
[u^2u_2]T^u&=-\tfrac19(4a_1^2+9a_2b_1),\\
T^v\big|_{v_i=0}
&=\tfrac{b_1}{3}\bigl[(2a_1-9b_2)u^2u_2-(2a_1+15b_2)uu_1^2\bigr].
\end{align*}
If $K_3|_{v_i=0}=(\rho u^3,\sigma u^3)$, then
\[
[K_3,Q_1]\big|_{v_i=0}
=\bigl(6\rho uu_1^2,-6\sigma(u^2u_2+uu_1^2)\bigr).
\]
Thus $[u^2u_2]T^u=0$ and $[u^2u_2]T^v=[uu_1^2]T^v$. Since $b_1\ne0$, we obtain
\[
4a_1^2+9a_2b_1=0,\qquad 2a_1+3b_2=0.
\]
Interchanging $u,v$ in $K_2,Q_2$ interchanges $a_1,b_3$, $a_3,b_1$ and $a_2,2b_2$. The linear part $Q_1$ changes sign, which leaves the two coefficient tests unchanged. Since $a_3\ne0$, the terms involving $v$ alone give
\[
2b_3^2+9a_3b_2=0,\qquad 3a_2+4b_3=0.
\]
It follows that $a_2b_1=-b_2^2$ and $8a_3b_2=-a_2^2$. If $b_2\ne0$, then $a_2\ne0$ and we have \eqref{B:eq:famI}. If $b_2=0$, then $a_2=a_1=b_3=0$, giving (II).

Conversely, the rescalings in Remark~\ref{B:rem:orbit} below put the two families into the normal forms of Lemmas~\ref{B:lem:I} and~\ref{B:lem:II}, respectively. In each form the indicated $K_3$ gives a $3$-approximate symmetry of order $2$. These verifications use only the displayed normal forms.
\end{proof}

\begin{rem}\label{B:rem:orbit}
Family (I) is the orbit of the Boussinesq quadratic part \eqref{eq:bqpar} under \eqref{eq:scal}. Take $\alpha=-2/b_2$ and $\beta=-4/a_2$. Then $\alpha a_1=3$, $\beta a_2=-4$, $\alpha b_2=-2$, $\beta b_3=3$, and
\[
\frac{\beta^2}{\alpha}\,a_3=\frac{16}{a_2^2}\Bigl(-\frac{b_2}2\Bigr)\Bigl(-\frac{a_2^2}{8b_2}\Bigr)=1,\qquad
\frac{\alpha^2}{\beta}\,b_1=\frac4{b_2^2}\Bigl(-\frac{a_2}4\Bigr)\Bigl(-\frac{b_2^2}{a_2}\Bigr)=1 ,
\]
so \eqref{eq:scal} maps \eqref{B:eq:famI} to \eqref{eq:bqpar}. Conversely \eqref{eq:scal} maps \eqref{eq:bqpar} into (I). In family (II), \eqref{eq:scal} with $\beta^3=1/(a_3^2b_1)$, $\alpha=\beta^2a_3$ (real if $a_3,b_1$ are real) gives $a_3=b_1=1$.
\end{rem}

%=====================================================================
\subsection{The symmetry of order 2}\label{B:sec:order2}

In both families $e=f=0$, so $k_{vv}=a_3L$, $k'_{uu}=b_1L$, and $g_{\cc}(2)=L$ in these two channels. By Lemma \ref{lem:quadgcd} with $k=2$, $\Gw_{\cc}/g_{\cc}(2)$ divides $\hat k_{\cc}$ in every channel. Hence there is a $2$-approximate symmetry of order $2$ (given explicitly in Lemmas \ref{B:lem:II} and \ref{B:lem:I}) with linear part
\[
Q_1=(u_2,\ -v_2).
\]
Suppose that $Q$ is a symmetry or a $p$-approximate symmetry with this linear part, where $p\ge3$. Since the bracket with $K$ raises weight by four, the projection of $Q$ onto weight two satisfies the same equations and has the same linear part. By Lemma~\ref{lem:inj}(b), it equals $Q$. Both components have weight four, so $Q=Q_1+Q_2$ with $Q_2$ a quadratic form in $u,v$ without derivatives. The system $K$ has degree at most three. The only possible nonzero parts of $[K,Q]$ have degrees two, three and four, with equations
\begin{align}
&[K_1,Q_2]+[K_2,Q_1]=0, \label{B:eq:o2}\\
&[K_2,Q_2]+[K_3,Q_1]=0, \label{B:eq:o3}\\
&[K_3,Q_2]=0. \label{B:eq:o4}
\end{align}
For $p=3$ only \eqref{B:eq:o2} and \eqref{B:eq:o3} are required. For $p\ge4$ the three equations already give a genuine symmetry.

By Lemma~\ref{lem:inj}, \eqref{B:eq:o2} determines $Q_2$. In a cubic channel the symbol of $[K_3,Q_1]$ is $\GO_{\cc}\kappa_{\cc}$, where now $\GO_{\cc}=c_a(x+y+z)^2-\sum c_{b_i}\eta_i^2$ with $c_u=1$, $c_v=-1$. This is a nonzero polynomial in every channel (it contains the monomial $2c_axy$). So $K_3\mapsto[K_3,Q_1]$ is injective on the cubic parts, and \eqref{B:eq:o3} determines $K_3$.

\begin{lem}\label{B:lem:II}
Let $K_2=\bigl(2vv_2+v_1^2,\ 2uu_2+u_1^2\bigr)$, i.e.\ family (II) with $a_3=b_1=1$. Then \eqref{B:eq:o2} holds with $Q_2=(v^2,u^2)$, \eqref{B:eq:o3} forces $K_3=(u^2v,\ -uv^2)$, and then
\[
[K_3,Q_2]=\bigl(-u^4-4uv^3,\ \ 4u^3v+v^4\bigr)\ne0 .
\]
So no system \eqref{eq:sys22} with this quadratic part has a symmetry with linear part $(u_2,-v_2)$.
\end{lem}
\begin{proof}
We give the $u$-components explicitly. The $v$-components follow by the same substitutions. Using $D^4(v^2)=2vv_4+8v_1v_3+6v_2^2$ and $D^2(2vv_2+v_1^2)=2vv_4+6v_1v_3+4v_2^2$, we obtain
\begin{align*}
[K_1,Q_2]^u&=2v(-v_4)-D^4(v^2)=-4vv_4-8v_1v_3-6v_2^2,\\
[K_2,Q_1]^u&=D^2K^u_2-\bigl(2(-v_2)v_2+2v(-v_4)+2v_1(-v_3)\bigr)=4vv_4+8v_1v_3+6v_2^2 .
\end{align*}
At degree $3$, $Q^v_2=u^2$ gives
\begin{align*}
[K_2,Q_2]^u&=2v\,K^v_2-\bigl(2u^2v_2+2v\,D^2(u^2)+2v_1D(u^2)\bigr)=-2u_1^2v-4uu_1v_1-2u^2v_2,\\
[K_3,Q_1]^u&=D^2(u^2v)-\bigl(2uv\,u_2-u^2v_2\bigr)=2u_1^2v+4uu_1v_1+2u^2v_2 ,
\end{align*}
so \eqref{B:eq:o3} holds with $K^u_3=u^2v$. The $v$-component gives $K^v_3=-uv^2$, and uniqueness was shown above. At degree $4$ we find
\[
[K_3,Q_2]^u=Q^u_{2*}[K_3]-K^u_{3*}[Q_2]=2v(-uv^2)-\bigl(2uv\cdot v^2+u^2\cdot u^2\bigr)=-u^4-4uv^3 ,
\]
and similarly $[K_3,Q_2]^v=2u\cdot u^2v-\bigl(-v^2\cdot v^2-2uv\cdot u^2\bigr)=4u^3v+v^4$.
\end{proof}

For general $a_3b_1\ne0$, undoing the rescaling gives $Q_2=(a_3v^2,b_1u^2)$, $K_3=(a_3b_1u^2v,-a_3b_1uv^2)$ and $[K_3,Q_2]=\bigl(-a_3b_1u(4a_3v^3+b_1u^3),\ a_3b_1v(a_3v^3+4b_1u^3)\bigr)$, in agreement with Lemma \ref{B:lem:II} and Remark \ref{B:rem:orbit}.

\begin{lem}\label{B:lem:I}
Let $K_2$ be the quadratic part \eqref{eq:bqpar} of the Boussinesq fourth flow. Then \eqref{B:eq:o2} holds with $Q_1=(u_2,-v_2)$ and $Q_2=\bigl((u-v)^2,(u-v)^2\bigr)$. If \eqref{eq:sys22} has a symmetry with linear part $(u_2,-v_2)$, then $K_3=\frac43\bigl((u-v)^3,(u-v)^3\bigr)$, i.e.\ \eqref{eq:sys22} is \eqref{eq:bq}.
\end{lem}
\begin{proof}
Equation \eqref{B:eq:o2} involves only $K_1,K_2$, and the symmetry $S_0$ of \eqref{eq:bq}, whose quadratic part is $\bigl((u-v)^2,(u-v)^2\bigr)$, satisfies it. This is the first statement. Let $Q=Q_1+Q_2$ be a symmetry with linear part $(u_2,-v_2)$. By uniqueness, $Q_2=\bigl((u-v)^2,(u-v)^2\bigr)$. Equation \eqref{B:eq:o3} then determines $K_3$ uniquely, and the cubic part of \eqref{eq:bq} satisfies it because $S_0$ is a symmetry of \eqref{eq:bq}. Hence $K_3$ is the cubic part of \eqref{eq:bq}.
\end{proof}

Undoing the rescaling in family (I) gives $Q_2=-\frac{(2b_2u-a_2v)^2}{8b_2}\bigl(1,\frac{2b_2}{a_2}\bigr)$, $K_3=\frac{(2b_2u-a_2v)^3}{24b_2}\bigl(1,\frac{2b_2}{a_2}\bigr)$ and $[K_3,Q_2]=0$. Under the scaling of Remark \ref{B:rem:orbit}, $2b_2u-a_2v=-4(U-V)$ and these become the data of \eqref{eq:bq}.

%=====================================================================
\subsection{End of the proof}\label{B:sec:proof}

\begin{proof}[Proof of Theorem B]
(ii)$\Rightarrow$(i). The substitution maps symmetries to symmetries and preserves orders and homogeneity, and \eqref{eq:bq} has the symmetry $S_0$ of order $2$.

\emph{(i)$\Rightarrow$(ii).} Let $H$ be a nontrivial homogeneous symmetry of order $m_0$. Proposition~\ref{prop:spec} gives the required spectrum after normalisation. Its truncation through degree three satisfies the hypotheses of Proposition~\ref{B:prop:cub}. Lemma~\ref{B:lem:solve} and Remark~\ref{B:rem:orbit} put $K_2$, by real rescaling, into one of the two normal forms. In either case an order-two $2$-approximate symmetry with linear part $(u_2,-v_2)$ exists. Theorem~\ref{thm:main} lifts it to a genuine symmetry. Lemma~\ref{B:lem:II} rules out family (II), and Lemma~\ref{B:lem:I} determines the cubic part in family (I). This proves (ii).

\emph{The symmetries of \eqref{eq:bq}.} By Example~\ref{ex:bq} and Theorem~\ref{thm:main} with $H=S_0$, \eqref{eq:bq} has symmetries with spectrum of Boussinesq type exactly at the orders $k\ge2$ with $3\nmid k$. By Proposition~\ref{prop:spec} every $2$-approximate symmetry of order $k\ge2$, hence every symmetry of a single order $k\ge2$, has spectrum of Boussinesq type, and by Lemma~\ref{lem:inj} a symmetry is determined by its linear part. So the space of homogeneous symmetries of weight $k\ge2$ has dimension $1$ for $3\nmid k$ and $0$ for $3\mid k$, and all symmetries commute (Lemma~\ref{lem:inj}). These statements are invariant under rescaling.
\end{proof}

\begin{proof}[Proof of Theorem B$'$]
All arguments in the proof of Theorem~\ref{thm:B} apply over $\CC$, using the complex rescalings in Remark~\ref{B:rem:orbit}. The same dimensions and commutativity follow as well.
\end{proof}

%=====================================================================
\section{Finite-degree classification and further consequences}\label{sec:remarks}
\subsection{The exceptional system at cubic degree}

\begin{prop}\label{B:rem:cross}
Consider the system
\begin{equation}\label{B:eq:cross}
u_t=u_4+2vv_2+v_1^2+u^2v,\qquad v_t=-v_4+2uu_2+u_1^2-uv^2 .
\end{equation}
For every $k\ge2$, its space of homogeneous $3$-approximate symmetries of weight $k$ has dimension one when $3\nmid k$ and zero otherwise. It has no nontrivial $4$-approximate symmetry.
\end{prop}
\begin{proof}
Proposition~\ref{prop:spec} and Lemma~\ref{lem:quadgcd} give the asserted orders at degree two, since the pure coupling symbols are $L$ and the other four symbols vanish. Lemma~\ref{B:lem:II} gives a $3$-approximate symmetry of order two. Corollary~\ref{cor:trunc} now gives all the stated orders at degree three, and Lemma~\ref{lem:inj} gives uniqueness for a fixed linear part. If any nontrivial order survived through degree four, Proposition~\ref{prop:spec} and Corollary~\ref{cor:trunc} with $p=4$ would give a $4$-approximate symmetry of order two. At weight two its terms of degrees three and four vanish, contradicting the nonzero quartic bracket in Lemma~\ref{B:lem:II}.
\end{proof}

\subsection{The weight range}

\begin{thm}\label{thm:full}
Let $K$ be homogeneous with weights $\mu,\nu\ge2$ and non-triangular quadratic part. Work over $\RR$ or $\CC$, allowing nonzero rescalings of the two fields over the same field.
\begin{enumerate}[label=(\roman*)]
\item A nontrivial $3$-approximate symmetry exists if and only if $\mu=\nu=2$ and the system is a rescaling of \eqref{eq:bq} or \eqref{B:eq:cross}.
\item A nontrivial $4$-approximate symmetry exists if and only if $\mu=\nu=2$ and the system is a rescaling of \eqref{eq:bq}. This is also equivalent to the existence of a nontrivial homogeneous symmetry and to integrability.
\end{enumerate}
\end{thm}

\begin{proof}
Assume that there is a $3$-approximate symmetry of order $m\ge2$, $m\ne4$.

\emph{The boundary of \eqref{eq:weights}.}
If $\mu\ge2\nu$, the degree of $k'_{uu}$ would be at most $4-3\nu<0$, so it vanishes. Non-triangularity requires $k'_{uv}\ne0$. As $4-\mu\le0$, this is possible only for $(\mu,\nu)=(4,2)$ and constant $k'_{uv}$. Write $Q_1=(c\,u_m,d\,v_m)$. By \eqref{eq:quad} and \eqref{eq:fac2}, $\xi+\zeta$ divides $k'_{uv}\GO_{\ch{v;uv}}$. Evaluation at $\xi=-\zeta$ gives $d=(-1)^{m+1}c$. Lemma~\ref{lem:quadgcd} would then require $P'$ to divide a nonzero constant. The case $\nu\ge2\mu$ follows by interchange. Thus \eqref{eq:weights} holds and Proposition~\ref{prop:spec} gives the Boussinesq spectrum.

\emph{Reduction of the weights.}
Suppose, after interchanging the fields and reversing time if necessary, that $\nu>2$. Then $k_{uv}=0$ since its degree is less than two and $P$ must divide it. Hence $k_{vv}\ne0$. In channel $\ch{u;uuv}$ the cubic symbol vanishes, since its derivative order would be $4-\mu-\nu<0$. In \eqref{eq:T} only term (IV) can contribute to \eqref{eq:restrict}. Taking $F=\Theta$ gives
\[
 \frac{k_{vv}(x+y,z)\,k'_{uu}(x,y)}{L(x+y,z)^2}=0
 \qquad\text{in }\operatorname{Frac}(\CC[x,y,z]/(\Theta)).
\]
A nonzero homogeneous binary form splits over $\CC$ into linear factors, or is a nonzero constant. Both substitutions have rank two. Thus no such form becomes divisible by the irreducible quadratic $\Theta$, and $k'_{uu}=0$. Non-triangularity now gives $k'_{uv}\ne0$. Its degree $4-\mu$ must be at least two by the factor $P'$, so $\mu=2$. Lemma~\ref{lem:missing} gives a contradiction. This proves $\mu=\nu=2$.

\emph{The two normal forms.}
Lemma~\ref{B:lem:solve} and Remark~\ref{B:rem:orbit} put the quadratic part in one of the two normal forms. In both cases the order-two symmetry through degree two extends through degree three by Corollary~\ref{cor:trunc}. Its cubic term vanishes by weight. Hence \eqref{B:eq:o3} determines $K_3$ uniquely, giving precisely the two cubic parts in \eqref{eq:bq} and \eqref{B:eq:cross} by Section~\ref{B:sec:order2}. Conversely, both systems have the required symmetry through degree three. Proposition~\ref{B:rem:cross} excludes the second system at degree four, and the first has an infinite hierarchy by Theorem~\ref{thm:B} and its complex version. A genuine symmetry truncates to any finite degree. Finally, the weight decomposition of any symmetry consists of symmetries, and diagonal linear parts determine them by Lemma~\ref{lem:inj}. Unbounded orders therefore imply a nontrivial homogeneous symmetry.
\end{proof}

\subsection{Constant specialisations of entry 4.2}

\begin{prop}\label{prop:vdK}
Consider \eqref{eq:sys} with the quadratic part in Remark~\ref{rem:spec}(3). Assume that the six parameters are constants and that $K_2$ is non-triangular. Higher-degree terms may be arbitrary differential polynomials, and homogeneity is not required. Every $3$-approximate symmetry is a linear combination of $(u_1,v_1)$ and $K_1+K_2+K_3$. Every genuine symmetry is a linear combination of $(u_1,v_1)$ and $K$.
\end{prop}
\begin{proof}
Let $Q_1+Q_2+Q_3$ be a $3$-approximate symmetry. By Lemma~\ref{lem:inj}, $Q_1=\sum_{j\ge0}(c_j u_j,d_j v_j)$ is a finite sum. Each nonzero quadratic symbol of $K$ is homogeneous in the frequencies, although its degree varies across channels. In a fixed nonzero channel the summand of $\hat k_{\cc}\GO_{\cc}$ coming from order $j$ is homogeneous of degree $\deg\hat k_{\cc}+j$. Since the ideal $(\Gw_{\cc})$ is homogeneous, the divisibility in \eqref{eq:quad} holds separately for each $j$. For $j=0$ each product on its right has degree at most two, hence is zero. The four coupling equations of Remark~\ref{rem:hom}(1) and non-triangularity exclude such a term. For $j\ge1$ with $(c_j,d_j)\ne(0,0)$, put $\chi_j=(-1)^{j+1}$. Then a nonzero mixed symbol proportional to $P$ or $P'$ forces $d_j=\chi_j c_j$ by evaluation at $\xi=-\zeta$. If both mixed symbols vanish, both pure coupling symbols are nonzero constants. Evaluation at $(\omega,1)$ in the two pure channels as in Step~3 of Section~\ref{sec:spec} again forces $d_j=\chi_j c_j$ and excludes $3\mid j$.

Subtract multiples of translation and of the truncation of $K$ to remove orders one and four. If anything remains, its highest linear order $m$ satisfies $m\ge2$ and $m\ne4$. In every cubic channel the polynomial $\GO$ is nonzero modulo the corresponding $F$. Indeed its highest homogeneous part is nonzero modulo $F$ by Proposition~\ref{prop:L1}. Thus \eqref{eq:restrict} applies even to this sum of orders.

Suppose first that $k'_{uv}=b_2P'$ with $b_2\ne0$. In the $\ch{v;uuv}$ channel take homogeneous degree zero in \eqref{eq:restrict}, using simultaneous dilation of $x,y,z$. Since $C_3'$ is homogeneous, the substitution $(x,y,z)\mapsto(\tau x,\tau y,\tau z)$ permits comparison of powers of $\tau$ in the fraction field. Each denominator $\Gw_\alpha$ has degree four. Terms containing the constant $k'_{uu}$ have numerator degree at most two and hence negative total degree. The remaining terms are exactly the two fractions in Lemma~\ref{lem:missing}, with $k_{uu}=a_1\Gamma/3$ and with $\kappa$ now the constant term of the cubic symbol. The polynomial evaluation in that lemma forces $b_2=0$, a contradiction. Interchanging the fields rules out $k_{uv}\ne0$ in the same way.

If both mixed symbols vanish, put $k_{vv}=A$ and $k'_{uu}=B$, so $AB\ne0$. In $\ch{u;uuv}$, \eqref{eq:restrict} reduces to
\[
 AB+L(x+y,z)^2\,\hat k_{3,\ch{u;uuv}}\equiv0\pmod{\Theta}.
\]
Its constant term is $AB$, which is impossible. Thus the subtracted approximate symmetry is zero. The assertion for genuine symmetries follows by truncation and uniqueness from the linear part.
\end{proof}

\subsection{Second-order systems and other even orders}

\begin{rem}[Second-order systems]\label{rem:SW04}
For comparison with the second-order classification of Sanders and Wang \cite[\S6.2]{SW04}, take $\sigma_1\sigma_2\ne0$. After the substitution $u=\alpha U$, $v=\beta V$ in $S_0$ with $\alpha=-\sigma_2^2/\sigma_1$, $\beta=-\sigma_2$, reverse the time variable and relabel the fields. This gives
\[
u_\tau=-u_2+\frac{\sigma_2^2}{\sigma_1}u^2-2\sigma_2uv+\sigma_1v^2,\qquad v_\tau=v_2+\frac{\sigma_2^3}{\sigma_1^2}u^2-\frac{2\sigma_2^2}{\sigma_1}uv+\sigma_2v^2 .
\]
The two nonlinear terms are $\sigma_1(\sigma_2u/\sigma_1-v)^2$ and $\sigma_2(\sigma_2u/\sigma_1-v)^2$. This explains the normalisation of the second-order flow used here. The fourth-order classification also requires the restriction on $K_2$ in Section~\ref{B:sec:cubic} and the degree-four test in Lemma~\ref{B:lem:II}.
\end{rem}

\begin{rem}[Other even orders]\label{rem:evenn}
The common-factor calculation of Proposition~\ref{prop:L2} also works for even $n\ge2$ and leading coefficients $1,-1$. With $Q_1=(u_m,\chi_m v_m)$, $m\ge2$, the four nonzero restrictions in Step~4 remain nonzero by the binomial theorem, and the ratios in Step~5 become $(m/n)\eta^{m-n}$. Thus the first restriction is $(m/n)(y^{m-n}-x^{m-n})B$. A general lifting theorem would also have to address the other factors of the cubic dispersion polynomials.
\end{rem}

\section{Conclusion and open problems}\label{sec:concl}
For systems with linear part $(u_4,-v_4)$, one nontrivial symmetry of Boussinesq type forces two quadratic expressions to vanish on the common cubic factors. This removes the obstruction to lifting at every admissible order of the same spectral type. The argument also gives a lifting theorem at each finite degree. If the quadratic part is non-triangular and both weights are at least two, a nontrivial $3$-approximate symmetry leaves precisely two normal forms, \eqref{eq:bq} and \eqref{B:eq:cross}. Only the Boussinesq flow \eqref{eq:bq} admits a nontrivial $4$-approximate symmetry.

Several questions remain. Can one control the other cubic factors for general even order? Which spectral restrictions replace Proposition~\ref{prop:spec} for different ratios of leading coefficients? Finally, for smaller weights such as $(1,1)$ and $(1,2)$, additional quadratic symbols and higher polynomial degrees are possible. A classification in that range would have to account for them.


\small\begin{thebibliography}{99}\raggedright
\bibitem{Beu97} F. Beukers, On a sequence of polynomials, \emph{J. Pure Appl. Algebra} 117--118 (1997) 97--103. \href{https://doi.org/10.1016/S0022-4049(97)00006-6}{DOI 10.1016/S0022-4049(97)00006-6}.
\bibitem{BSW01} F. Beukers, J. A. Sanders, J. P. Wang, On integrability of systems of evolution equations, \emph{J. Differential Equations} 172(2) (2001) 396--408. \href{https://doi.org/10.1006/jdeq.2000.3859}{DOI 10.1006/jdeq.2000.3859}.
\bibitem{BSW98} F. Beukers, J. A. Sanders, J. P. Wang, One symmetry does not imply integrability, \emph{J. Differential Equations} 146(1) (1998) 251--260. \href{https://doi.org/10.1006/jdeq.1998.3426}{DOI 10.1006/jdeq.1998.3426}.
\bibitem{DS85} V. G. Drinfel'd, V. V. Sokolov, Lie algebras and equations of Korteweg--de Vries type, \emph{J. Soviet Math.} 30(2) (1985) 1975--2036. \href{https://doi.org/10.1007/BF02105860}{DOI 10.1007/BF02105860}.
\bibitem{Fokas87} A. S. Fokas, Symmetries and integrability, \emph{Stud. Appl. Math.} 77(3) (1987) 253--299. \href{https://doi.org/10.1002/sapm1987773253}{DOI 10.1002/sapm1987773253}.
\bibitem{Fou03} M. V. Foursov, Towards the complete classification of homogeneous two-component integrable equations, \emph{J. Math. Phys.} 44(7) (2003) 3088--3096. \href{https://doi.org/10.1063/1.1580998}{DOI 10.1063/1.1580998}.
\bibitem{MNW08} A. V. Mikhailov, V. S. Novikov, J. P. Wang, Symbolic representation and classification of integrable systems, in M. A. H. MacCallum and A. V. Mikhailov (eds.), \emph{Algebraic Theory of Differential Equations}, LMS Lecture Note Series 357, Cambridge Univ. Press, Cambridge, 2009, pp. 156--216. \href{https://doi.org/10.1017/CBO9780511721564.006}{DOI 10.1017/CBO9780511721564.006}. \href{https://arxiv.org/abs/0712.1972}{arXiv:0712.1972}.
\bibitem{MNW05} A. V. Mikhailov, V. S. Novikov, J. P. Wang, Partially integrable nonlinear equations with one higher symmetry, \emph{J. Phys. A} 38(20) (2005) L337--L341. \href{https://doi.org/10.1088/0305-4470/38/20/L02}{DOI 10.1088/0305-4470/38/20/L02}. \href{https://arxiv.org/abs/nlin/0601047}{arXiv:nlin/0601047}.
\bibitem{MNW07} A. V. Mikhailov, V. S. Novikov, J. P. Wang, On classification of integrable nonevolutionary equations, \emph{Stud. Appl. Math.} 118(4) (2007) 419--457. \href{https://doi.org/10.1111/j.1467-9590.2007.00376.x}{DOI 10.1111/j.1467-9590.2007.00376.x}. \href{https://arxiv.org/abs/nlin/0601046}{arXiv:nlin/0601046}.
\bibitem{MNW26} A. V. Mikhailov, V. S. Novikov, J. P. Wang, Global results on the classification of two-component integrable evolutionary systems, \href{https://arxiv.org/abs/2606.25802}{arXiv:2606.25802} (2026).
\bibitem{MSS91} A. V. Mikhailov, A. B. Shabat, V. V. Sokolov, The symmetry approach to classification of integrable equations, in V. E. Zakharov (ed.), \emph{What is Integrability?}, Springer Series in Nonlinear Dynamics, Springer, Berlin, 1991, pp. 115--184. \href{https://doi.org/10.1007/978-3-642-88703-1\_4}{DOI 10.1007/978-3-642-88703-1\_4}.
\bibitem{MSY87} A. V. Mikhailov, A. B. Shabat, R. I. Yamilov, The symmetry approach to the classification of non-linear equations. Complete lists of integrable systems, \emph{Russian Math. Surveys} 42(4) (1987) 1--63. \href{https://doi.org/10.1070/RM1987v042n04ABEH001441}{DOI 10.1070/RM1987v042n04ABEH001441}.
\bibitem{SW98} J. A. Sanders, J. P. Wang, On the integrability of homogeneous scalar evolution equations, \emph{J. Differential Equations} 147(2) (1998) 410--434. \href{https://doi.org/10.1006/jdeq.1998.3452}{DOI 10.1006/jdeq.1998.3452}.
\bibitem{SW04} J. A. Sanders, J. P. Wang, On the integrability of systems of second order evolution equations with two components, \emph{J. Differential Equations} 203(1) (2004) 1--27. \href{https://doi.org/10.1016/j.jde.2004.04.010}{DOI 10.1016/j.jde.2004.04.010}.
\bibitem{vdK09} P. H. van der Kamp, Global classification of two-component approximately integrable evolution equations, \emph{Found. Comput. Math.} 9(5) (2009) 559--597. \href{https://doi.org/10.1007/s10208-009-9041-9}{DOI 10.1007/s10208-009-9041-9}. \href{https://arxiv.org/abs/0710.2233}{arXiv:0710.2233}.
\bibitem{vdKS02} P. H. van der Kamp, J. A. Sanders, Almost integrable evolution equations, \emph{Selecta Math. (N.S.)} 8(4) (2002) 705--719. \href{https://doi.org/10.1007/BF02637315}{DOI 10.1007/BF02637315}.
\end{thebibliography}
\end{document}